\documentclass[11pt,a4paper]{article}
\usepackage{jheppub}
\usepackage[T1]{fontenc}
\usepackage[utf8]{inputenc}
\usepackage{lmodern}
\usepackage{booktabs,array,microtype,tikz,adjustbox,placeins,needspace,float}
\usepackage[compatibility=false,font=small,labelfont=bf,labelsep=period]{caption}
\newcommand{\Bbar}{\overline B}
\newcommand{\sref}[2]{\href{#2}{[#1]}}
\newcommand{\brref}[3]{\sref{#1}{#2}\,\ensuremath{#3}}

\title{Direct CP violation in two-body nonleptonic weak decays
of $B^0$ and $B_s^0$ mesons}
\author[a]{B.~Dehghanzad}
\author[a,b]{and K.~Azizi\note{Corresponding author: K.~Azizi
(\texttt{kazem.azizi@ut.ac.ir}).}}

\affiliation[a]{Department of Physics, University of Tehran,
North Karegar Avenue, Tehran 14395-547, Iran}

\affiliation[b]{Department of Physics, Faculty of Engineering and Natural Sciences,
Dogus University, Dudullu-\"Umraniye, 34775 Istanbul, T\"urkiye}

\emailAdd{bdehghan@cern.ch}

\emailAdd{kazem.azizi@ut.ac.ir}

\abstract{We study eight two-body nonleptonic weak decays of $B^0$ and $B_s^0$
mesons. Each decay produces either two charged pseudoscalar mesons
or two charged vector mesons. We calculate the branching fractions
and direct CP asymmetries using generalized naive factorization
with three choices for the effective colour number,
$N_c^{\mathrm{eff}}=2,3,\infty$. Direct CP violation requires interfering contributions with different weak and strong phases. With real coefficients, naive factorization gives zero direct CP asymmetry for these decays. We use effective coefficients $a_i$ that include strong phases from penguin loops. We compare our predictions with available measurements and with results from perturbative QCD and QCD factorization. In all of the channels that have been studied, predictions on branching fractions and in some of them CP asymmetries agree well with the experimental data and other phenomenological results. Especially for the $\pi^+\pi^-$ and $K^+K^-$ channels, the branching-fraction intervals overlap the experimental ranges for all three colour choices. However, in both channels, each choice gives a direct CP asymmetry with a sign opposite to that of the measured central value.
}

\begin{document}
\maketitle
\flushbottom

\section{Introduction}
The Standard Model (SM) of particle physics has been a very successful theory in explaining a wide range of
phenomena so far, although it has some deficiencies such as the lack of a sufficient explanation of the matter–antimatter asymmetry in the Universe. If the early Universe began with equal amounts of matter and
antimatter, a mechanism is needed to produce the observed excess of matter over antimatter. Sakharov
identified three necessary conditions for such a mechanism: baryon-number
violation, violation of $C$ and $CP$ symmetries, and deviation from thermal
equilibrium~\cite{Sakharov,PDG}.

The first evidence for CP violation came from neutral kaon decays in
1964~\cite{Christenson1964}. Subsequent experiments also observed CP
violation in other systems, including $B$ meson decays~\cite{PDG}.
More generally, experiments have established that weak interactions
violate each of the discrete symmetries $C$, $P$, $CP$, and $T$.
All four remain consistent with experimental tests of strong and
electromagnetic interactions~\cite{PDG}. In the following we continue with this subject by answering some related fundamental questions.

\textbf{How does CP violation arise in the SM?} It all starts with the difference between the quarks' mass eigenstates and their weak-interaction eigenstates. To describe how quarks propagate, we use the mass eigenstates. Each has a definite mass and, for a given momentum, a definite energy. To describe how quarks couple to the $W^\pm$ bosons, we should use the weak interaction eigenstates. Cabibbo introduced a single mixing angle to relate these two bases~\cite{Cabibbo1963}.

With three generations, the mixing matrix becomes $3\times3$. This matrix is called the Cabibbo--Kobayashi--Maskawa (CKM) matrix. In the convention used by Fleischer~\cite{Fleischer1997}, the up-type quarks are in their mass basis. The down-type fields in the charged weak current are related to
the mass eigenstates.

Because the CKM matrix is unitary, its elements satisfy the condition $V_{\mathrm{CKM}}^\dagger V_{\mathrm{CKM}}=\mathbf{1}$. After removing the phases that can be absorbed into the quark fields, four physical parameters remain. Considering these four parameters, there are different ways to represent this matrix. In the standard parametrization we write it with three mixing angles and one physical phase~\cite{Thomson}. This phase is the source of weak CP violation in the quark sector~\cite{KM}. Another option is the Wolfenstein parametrization, which we use in this work; it describes the same matrix with four real parameters, $\lambda$, $A$, $\bar\rho$ and $\bar\eta$~\cite{PDG2026CKM}. The values of these parameters are not known to us in advance. These are determined from
experimental measurements together with the theoretical expressions needed
to interpret them~\cite{PDG,BBL}.

\textbf{If the SM allows for this violation, what are we looking for?} The problem is, in the SM, the baryon asymmetry expected from the CKM mechanism is
several orders of magnitude smaller than the observed value~\cite{PDG}. This gives us a reason to study the quark sector more closely to
look for signs of a new source of CP violation and to see how well SM
predictions for CP asymmetries agree
with measurements~\cite{PDG,Fleischer2024}.

\textbf{How can we look for new sources of CP violation?} The thing is that the CKM parameters enter into several
processes. As we said above, we can determine these parameters
using the results of measurements along with theoretical
expressions. The way is to determine the CKM parameters from one set of measurements and
use them to predict observables in other channels. Comparing these
predictions with independent measurements tests the consistency of
the CKM description~\cite{Buras1998,PDG2026CKM}. For example, a new particle in a penguin loop could shift the CP asymmetry of a $B$ decay. If we use the SM to extract a CKM parameter from that measurement, we might get a different value from the one found in other decays. If the disagreement remains significant after we account for the uncertainties in both the prediction and the measurement, it could be a sign of new physics~\cite{London2020,Fleischer2024}.

\textbf{Why did we choose $B$ mesons?} We have two main reasons for this choice.
First, $B$ mesons have several decay channels, and different channels involve different combinations of CKM matrix elements. For example, the amplitude for $b\to d$ decays involves
$V_{ub}V_{ud}^*$ and the amplitude for $b\to s$ decays involves $V_{ub}V_{us}^*$. This feature allows us to check the same CKM parameters in several processes.

Second, in some nonleptonic $B$ decays, there are tree and penguin parts in the amplitude that lead to the same final state. A direct CP violation is nonzero only if the two amplitudes differ in both weak and strong phases~\cite{London2020,Fleischer2024}. The weak phases come from different CKM factors. The strong phases come from
strong interactions. For the latter, there is a contribution called "long-distance" and we cannot compute it perturbatively. Studying $B$ decays helps us with this problem. Their channels have different tree and penguin interference and some of them are related by flavour symmetries such as
U-spin~\cite{Fleischer2024,FleischerJaarsmaVos2023}. Therefore studying several channels helps us with this.
In addition, the $B$ factories and LHCb have measured most of the decays we
study~\cite{PDG}, so we can test our predictions.

\textbf{How should we interpret a difference between our
prediction and a measurement?} Several methods have been proposed to estimate the hadronic matrix
elements in nonleptonic $B$ decays. They differ in how they treat
nonperturbative effects and can therefore predict different branching
fractions and direct CP asymmetries for the same decay. The direct CP
asymmetry is particularly sensitive to the relative strong phase of
the interfering amplitudes. Both penguin loops and long-distance
rescattering can contribute to this phase~\cite{AKLCP,BBNS2000}.
Here we use generalized naive factorization. Our effective coefficients
include strong phases from penguin loops, but we do not calculate
long-distance rescattering explicitly.

If our prediction disagrees with a measurement, we should first take a closer look at our method. Before interpreting such a discrepancy as evidence for new
physics, we compare our predictions and those of other SM
approaches with the available data, taking both theoretical and
experimental uncertainties into account. Agreement with a measured
branching fraction can still leave the direct CP asymmetry poorly
described. We therefore examine the two observables together in each
of the decay channels.

We use generalized naive factorization with the effective coefficients
of Ali, Kramer and L\"u~\cite{AKLcoeff,AKLCP}. To see how our
predictions depend on the effective colour number, we repeat the
calculation for each channel at $N_c^{\mathrm{eff}}=2,3,\infty$.

The eight decay channels we study are
\begin{equation}
\label{eq:decay_channels}
\begin{array}{@{}r@{\;\to\;}cccc@{}}
\bar B^0
  & \pi^+\pi^-,
  & D^+D^-,
  & \rho^+\rho^-,
  & D^{*+}D^{*-}, \\[3pt]
\bar B_s^0
  & K^+K^-,
  & D_s^+D_s^-,
  & K^{*+}K^{*-},
  & D_s^{*+}D_s^{*-}.
\end{array}
\end{equation}
We use the rates for each decay and its CP conjugate to calculate
the CP-averaged branching fraction and the direct CP asymmetry.
For the direct asymmetry, we use the rates at $t=0$, before
neutral-meson mixing affects them. In decays to two vector mesons,
we sum the rates over all final-state polarizations before
calculating either observable.

The available measurements let us test how well the same method
describes both observables in charmless and double-charm decays.
We also compare our results with selected predictions from other
approaches, including QCD factorization and perturbative
QCD~\cite{BN,Chai2022}.

\section{Theoretical framework}
For a decay $\bar B_q^0\to f$, with $q=d,s$, we define the
amplitude as
\begin{equation}
A(\bar B_q^0\to f)\equiv
\langle f|\mathcal H_{\mathrm{eff}}|\bar B_q^0\rangle.
\label{eq:amplitude_definition}
\end{equation}

At energies well below the electroweak scale, we integrate out the $W$ boson and the top quark. Their effects enter the effective Hamiltonian through the Wilson coefficients that multiply the local operators~\cite{BBL}. For $|\Delta B|=1$,
$\Delta C=\Delta U=0$ transitions, the effective weak Hamiltonian in the
$O_1$--$O_{10}$ basis is~\cite{BBL,AKLcoeff,Fleischer1997}
\begin{equation}
\mathcal H_{\mathrm{eff}}
=\frac{G_F}{\sqrt{2}}\left[
\sum_{j=u,c}V_{jb}V_{jq}^{*}\sum_{i=1}^{2}C_i(\mu)O_i^j(\mu)
-V_{tb}V_{tq}^{*}\sum_{i=3}^{10}C_i(\mu)O_i(\mu)
\right]+\mathrm{h.c.}
\label{eq:weak_hamiltonian}
\end{equation}
Here $G_F$ is the Fermi constant, and $V_{ij}$ are the CKM matrix elements. We use $q=d$ for $b\to d$ transitions and $q=s$ for $b\to s$ transitions. We should add the Hermitian conjugate to make $\mathcal{H}_{\mathrm{eff}}$ Hermitian.

The Wilson coefficients $C_i(\mu)$ describe the short-distance contributions. Their initial values are determined at a scale of order $M_W$ by matching the effective-theory amplitudes to the corresponding SM amplitudes at the same order in perturbation theory. The renormalization group then evolves the coefficients to $\mu\sim m_b$, summing the large logarithms of $M_W/\mu$~\cite{BBL}.

In the convention of Ref.~\cite{AKLcoeff}, the current--current operators are
\begin{equation}
\begin{aligned}
O_1^u&=(\bar u b)_{V-A}(\bar q u)_{V-A},
&\qquad O_2^u&=(\bar u_\alpha b_\beta)_{V-A}
(\bar q_\beta u_\alpha)_{V-A},\\
O_1^c&=(\bar c b)_{V-A}(\bar q c)_{V-A},
&\qquad O_2^c&=(\bar c_\alpha b_\beta)_{V-A}
(\bar q_\beta c_\alpha)_{V-A}.
\end{aligned}
\label{eq:current_current_operators}
\end{equation}
The QCD penguin operators are
\begin{equation}
\begin{aligned}
O_3&=(\bar q b)_{V-A}\sum_{q'}(\bar q' q')_{V-A},
&\qquad O_4&=(\bar q_\alpha b_\beta)_{V-A}
\sum_{q'}(\bar q'_\beta q'_\alpha)_{V-A},\\
O_5&=(\bar q b)_{V-A}\sum_{q'}(\bar q' q')_{V+A},
&\qquad O_6&=(\bar q_\alpha b_\beta)_{V-A}
\sum_{q'}(\bar q'_\beta q'_\alpha)_{V+A}.
\end{aligned}
\label{eq:qcd_penguin_operators}
\end{equation}
The electroweak penguin operators are
\begin{equation}
\begin{aligned}
O_7&=\frac{3}{2}(\bar q b)_{V-A}\sum_{q'}e_{q'}(\bar q' q')_{V+A},
&\qquad O_8&=\frac{3}{2}(\bar q_\alpha b_\beta)_{V-A}
\sum_{q'}e_{q'}(\bar q'_\beta q'_\alpha)_{V+A},\\
O_9&=\frac{3}{2}(\bar q b)_{V-A}\sum_{q'}e_{q'}(\bar q' q')_{V-A},
&\qquad O_{10}&=\frac{3}{2}(\bar q_\alpha b_\beta)_{V-A}
\sum_{q'}e_{q'}(\bar q'_\beta q'_\alpha)_{V-A}.
\end{aligned}
\label{eq:electroweak_penguin_operators}
\end{equation}
At $\mu\sim m_b$, the sum over $q'$
includes the five active quark flavours $u,d,s,c,b$~\cite{AKLcoeff}.
The factor $e_{q'}$ is the electric charge of $q'$ in units of $e$.
The indices $\alpha$ and $\beta$ denote colour. When they are
omitted, colour is summed within each current. We use the notation
$(\bar q_1 q_2)_{V\mp A}\equiv\bar q_1\gamma^\mu(1\mp\gamma_5)q_2$,
with the Lorentz indices contracted between the two currents.

We write $A_f\equiv A(\bar B_q^0\to f)$ for the decay amplitude.
We use $\bar B^0\to\pi^+\pi^-$ to illustrate the tree and penguin
contributions at the quark level. We then show how we use
factorization to estimate the hadronic matrix elements.

\Needspace{9\baselineskip}
\subsection{Toward factorization: Tree and Penguin Topologies}

\begin{figure}[!htbp]
\centering
\includegraphics[width=\textwidth]{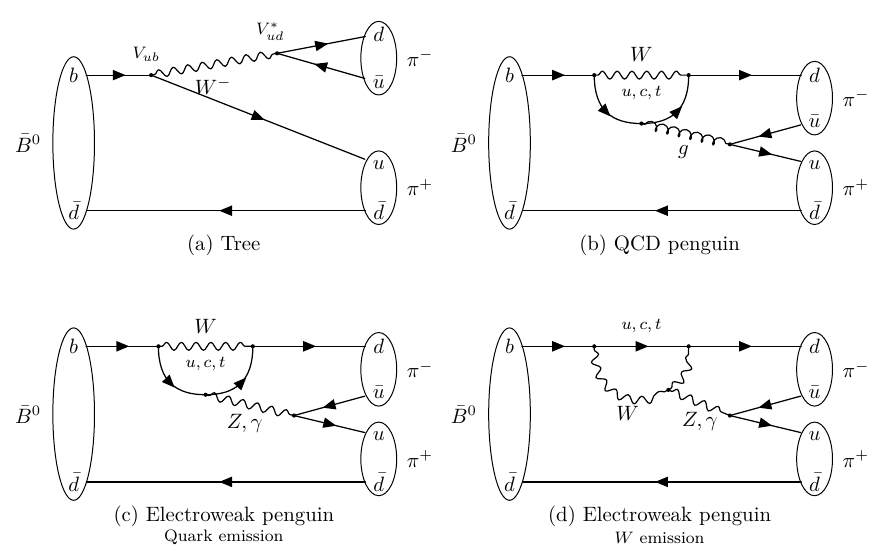}
\caption{Representative tree, QCD-penguin and electroweak-penguin
 topologies for $\bar B^0(b\bar d)\to\pi^+\pi^-$, following
 Ref.~\cite{Fleischer1997}.}
\label{fig:tree_penguin_topologies}
\end{figure}

For a concrete illustration of the physical picture,
figure~\ref{fig:tree_penguin_topologies} is drawn specifically for
$\bar B^0\to\pi^+\pi^-$, with the meson constituents shown explicitly.
The same classes of tree, QCD-penguin and electroweak-penguin emission
topologies apply to the other channels studied here, with the appropriate
quark flavours and final-state mesons.

As one can see in every diagram above, the decay contains a $\bar B^0\to\pi^+$ transition together with $\pi^-$ emission.

To obtain the amplitude for the meson decay, we need to calculate hadronic
matrix elements like,
\[
\langle M_1 M_2 \vert O_i \vert B\rangle,
\]
where $M_1$ and $M_2$ are the two final-state mesons. In general,
factorization aims to separate the short-distance contributions to this
matrix element from the long-distance effects of strong
interactions~\cite{BBNS2000}. The short-distance part depends only on the
large scale $m_b$, where the strong coupling is relatively small and perturbation theory applies. The Wilson
coefficients are determined by matching the effective theory to the SM near
$M_W$ and evolving them to $\mu\sim m_b$~\cite{BBL}, and further QCD
corrections can be calculated as a series in $\alpha_s(m_b)$. The
long-distance part involves scales of order $\Lambda_{\mathrm{QCD}}$. For
example, in the rest frame of the $B$ meson the light spectator quark has a
typical momentum of this size. At these scales the coupling is large and
perturbation theory is not reliable, so the calculation needs nonperturbative
inputs such as transition form factors~\cite{BBNS2000}. These inputs can come
from nonperturbative calculations or from experiment.

To see how these inputs enter the decay amplitude, we return to
the matrix element $\langle M_1M_2|O_i|B\rangle$. For example,
consider the contribution of $O_1^u$ to the emission diagram
for $\bar B^0\to\pi^+\pi^-$. In naive factorization, we
approximate this matrix element by the product of two current
matrix elements~\cite{AKLcoeff,AliGreub1998},
\[
\langle \pi^+\pi^- | O_1^u | \bar B^0 \rangle
\simeq
\langle \pi^+ | \bar u\gamma^\mu(1-\gamma_5)b
| \bar B^0 \rangle\,
\langle \pi^- | \bar d\gamma_\mu(1-\gamma_5)u
| 0 \rangle .
\]
The first factor describes the $\bar B^0\to\pi^+$ transition
and is expressed in terms of $B\to\pi$ form factors. The
second describes the creation of the $\pi^-$ from the vacuum
and is proportional to the pion decay constant $f_\pi$. The example above shows how naive factorization works for $O_1^u$.
We can treat the emission contributions from the other operators in
the same way, using colour and Fierz identities to rearrange the
quark fields where needed~\cite{AKLcoeff}.

But there is a point we should consider before applying factorization.
The Wilson coefficients $C_i(\mu)$ depend on the renormalization
scale $\mu$. At next-to-leading logarithmic accuracy, they also
depend on the renormalization scheme used to define the operators.
The full matrix elements
$\langle M_1 M_2 \vert O_i(\mu) \vert B\rangle$
depend on these choices as well. Individual terms can therefore
change with the scale and scheme, but this unphysical dependence
cancels in the sum
$\sum_i C_i(\mu)\langle M_1 M_2 \vert O_i(\mu) \vert B\rangle$~\cite{BurasEtAl1992,CiuchiniEtAl1994}. As we see in our example, the factorized matrix element
is expressed in terms of the form factors and decay constant. These quantities are independent of the
renormalization scale and scheme, so the factorized matrix element
alone cannot provide this cancellation~\cite{AliGreub1998}.

To account for the scale and scheme dependence, we follow
Ali, Kramer and L\"u~\cite{AKLcoeff}. They include the one-loop QCD corrections
to the quark-level matrix elements before applying factorization.
Here we briefly show the idea behind their work.
The details of the calculation are given in Sec.~2.2 of
Ref.~\cite{AKLcoeff}.

Let $\langle O_i\rangle^{(0)}$ be the tree-level matrix element
of $O_i$ between quark states. At tree level, this matrix element
is independent of the renormalization scheme. Including the
one-loop corrections and writing out the vertex terms
gives~\cite{AKLcoeff,BurasEtAl1992}
\begin{equation}
\langle O_i(\mu)\rangle
=
\langle O_i\rangle^{(0)}
+
\frac{\alpha_s(\mu)}{4\pi}
\sum_j
\left(r_V+\gamma_V\ln\frac{m_b}{\mu}\right)_{ij}
\langle O_j\rangle^{(0)}
+\cdots .
\label{eq:oneloop_matrix_element}
\end{equation}
Here $r_V$ contains the finite terms that depend on the scheme,
and $\gamma_V$ gives the coefficient of the logarithm.

In the amplitude, each matrix element is multiplied by its
Wilson coefficient $C_i(\mu)$. Leaving out the weak prefactors
for simplicity, we have
\begin{equation}
\mathcal{M}
=
\sum_i C_i(\mu)
\left[
  \langle O_i\rangle^{(0)}
  +
  \frac{\alpha_s(\mu)}{4\pi}
  \sum_j
  \left(r_V+\gamma_V\ln\frac{m_b}{\mu}\right)_{ij}
  \langle O_j\rangle^{(0)}
  +\cdots
\right].
\label{eq:amplitude_with_wilson}
\end{equation}
We can now collect all the terms that multiply the same
tree-level matrix element. Exchanging the labels $i$ and $j$
in the loop term of Eq.~\eqref{eq:amplitude_with_wilson} gives
\begin{equation}
\mathcal{M}
=
\sum_i
\underbrace{
\left[
  C_i(\mu)
  +
  \frac{\alpha_s(\mu)}{4\pi}
  \sum_j
  \left(r_V^T+\gamma_V^T\ln\frac{m_b}{\mu}\right)_{ij}
  C_j(\mu)
  +\cdots
\right]
}_{C_i^{\mathrm{eff}}}
\langle O_i\rangle^{(0)} .
\label{eq:effective_coefficient}
\end{equation}
The bracket gives the effective Wilson coefficient
$C_i^{\mathrm{eff}}$, as in Eq.~(7) of Ref.~\cite{AKLcoeff}. It contains
the original $C_i(\mu)$ and the loop corrections that multiply
$\langle O_i\rangle^{(0)}$. For operators that receive penguin
contributions, the dots include those terms as well~\cite{AKLcoeff}..

Ali, Kramer and L\"u then use these coefficients with the
factorized hadronic matrix elements. The finite one-loop terms
cancel the scheme dependence at this order. The logarithmic
terms cancel the dominant dependence on $\mu$, although some
scale dependence remains in the predicted
amplitude~\cite{AliGreub1998,AKLcoeff}.

\subsection{Fierz identities}
The factorization picture of the previous section requires one current
for the $B$-meson transition and another for meson creation from the
vacuum. Some operators are not initially written with the quark fields
and colour indices paired in this form. We therefore use two kinds of
identities: a colour-completeness relation to rearrange the colour
contractions, and Dirac Fierz identities to change which quark fields
belong to the same bilinear~\cite{AKLcoeff,Nishi2005}. These are exact
algebraic rewritings; the approximation enters when we evaluate the
resulting hadronic matrix elements.

\subsubsection{Colour rearrangement}
Only the colour-singlet part of a current can contribute to a separate
matrix element between colour-neutral mesons or between a meson and the
vacuum. To extract this part, we use the completeness relation for the
fundamental generators of $SU(N_c)$, normalized by
$\operatorname{Tr}(T^aT^b)=\delta^{ab}/2$~\cite{Nishi2005}:
\begin{equation}
\delta_{i\ell}\delta_{kj}
=\frac{1}{N_c}\delta_{ij}\delta_{k\ell}
+2\sum_a(T^a)_{ij}(T^a)_{k\ell}.
\label{eq:colour_completeness}
\end{equation}
Consequently, for Dirac matrices $\Gamma$ and $\Gamma'$,
\begin{equation}
(\bar q_{1,i}\Gamma q_{2,j})(\bar q_{3,j}\Gamma' q_{4,i})
= \frac{1}{N_c}(\bar q_1\Gamma q_2)(\bar q_3\Gamma' q_4)
+ 2\sum_a (\bar q_1 T^a\Gamma q_2)(\bar q_3 T^a\Gamma' q_4).
\label{eq:colour_current_decomposition}
\end{equation}
Here repeated colour indices are summed, and indices not displayed are
contracted within each bilinear. For QCD, $N_c=3$. The first term in
Eq.~\eqref{eq:colour_current_decomposition} is a product of two
colour-singlet currents. The second contains two colour-octet currents,
each carrying colour through the generator $T^a$.

After factorization, the second term would give two separate
single-current matrix elements between colour-singlet states. Each
factor is zero: a colour-octet current cannot connect two singlets.
Equivalently, the singlet colour contraction gives
$\operatorname{Tr}T^a=0$. The colour-octet term therefore contributes
zero within the factorized approximation.

Its full matrix element need not vanish. The octet indices of the two
currents are contracted with each other, so their product as a whole
is a colour singlet. Strong interactions linking the two currents can
give a nonzero contribution. Neglecting this full contribution is part
of naive factorization, rather than a consequence of the colour
identity~\cite{BBNS2000}.

Generalized factorization models some of the omitted effects by replacing
the factor $1/N_c$ in the coefficient combinations $a_i$
with $1/N_c^{\mathrm{eff}}$. This changes the phenomenological weight
of the factorized contributions. The operator algebra and the
Wilson-coefficient calculation still use the physical QCD value
$N_c=3$~\cite{AKLcoeff}.

The choices $N_c^{\mathrm{eff}}=2,3,\infty$ correspond to weights
$1/N_c^{\mathrm{eff}}=1/2,1/3,0$, respectively. The value $3$ retains
the usual factorized colour weight, $2$ increases this weight, and
$\infty$ removes these inverse-colour terms from the $a_i$. None of
these choices changes the physical number of colours.

We compare the branching fractions and direct CP asymmetries at these
values to test their sensitivity to this colour model. A small variation
means that a prediction is stable under this particular change of
assumption; a large variation means that it depends strongly on how the
colour-rearranged contributions are weighted~\cite{AKLcoeff}. This
comparison must be made for each observable separately. The spread is
a measure of model sensitivity, not a complete theoretical uncertainty,
and stability by itself does not establish the validity of
factorization~\cite{BBNS2000}.

\subsubsection{Dirac rearrangement}
The colour decomposition alone does not give every operator the
quark-field pairing required by factorization. We therefore use the
following four-dimensional Dirac Fierz identities for anticommuting
fields~\cite{NievesPal2004,Nishi2005}:
\begin{align}
(\bar\psi_1\psi_2)_{V-A}(\bar\psi_3\psi_4)_{V-A}
&=(\bar\psi_1\psi_4)_{V-A}(\bar\psi_3\psi_2)_{V-A},
\label{eq:fierz_left_left}\\
(\bar\psi_1\psi_2)_{V-A}(\bar\psi_3\psi_4)_{V+A}
&=-2(\bar\psi_1\psi_4)_{S+P}(\bar\psi_3\psi_2)_{S-P},
\label{eq:fierz_left_right}
\end{align}
where $(\bar\psi_i\psi_j)_{S\pm P}\equiv
\bar\psi_i(1\pm\gamma_5)\psi_j$.
For mathematical details on Fierz rearrangements, see
Ref.~\cite{NievesPal2004}.

\subsection{Hadronic matrix elements}
After the Fierz rearrangements, the matrix elements are parametrized by transition form factors and
meson decay constants. For $B\to P,V$
transitions, we use the form-factor definitions of
Ref.~\cite{FaustovFF}, with $q=p_B-p_F$ for $F=P,V$:
\begin{equation}
\begin{aligned}
\langle P(p_P)|\bar q\gamma^\mu b|B(p_B)\rangle
={}&f_+(q^2)\left[p_B^\mu+p_P^\mu
 -\frac{M_B^2-M_P^2}{q^2}q^\mu\right]\\
&+f_0(q^2)\frac{M_B^2-M_P^2}{q^2}q^\mu,\\
\langle P(p_P)|\bar q\gamma^\mu\gamma_5 b|B(p_B)\rangle
={}&0.
\end{aligned}
\label{eq:pseudoscalar_current_form_factors}
\end{equation}
For a vector final state,
\begin{equation}
\begin{aligned}
\langle V(p_V,\epsilon)|\bar q\gamma^\mu b|B(p_B)\rangle
={}&\frac{2iV(q^2)}{M_B+M_V}
 \varepsilon^{\mu\nu\rho\sigma}\epsilon^*_{\nu}p_{B\rho}p_{V\sigma},\\
\langle V(p_V,\epsilon)|\bar q\gamma^\mu\gamma_5 b|B(p_B)\rangle
={}&2M_VA_0(q^2)\frac{\epsilon^*\cdot q}{q^2}q^\mu\\
&+(M_B+M_V)A_1(q^2)
 \left[\epsilon^{*\mu}-\frac{\epsilon^*\cdot q}{q^2}q^\mu\right]\\
&-A_2(q^2)\frac{\epsilon^*\cdot q}{M_B+M_V}
 \left[p_B^\mu+p_V^\mu-\frac{M_B^2-M_V^2}{q^2}q^\mu\right],
\end{aligned}
\label{eq:vector_current_form_factors}
\end{equation}
where $\epsilon^\mu$ is the vector-meson polarization and
$\varepsilon^{\mu\nu\rho\sigma}$ is the Levi-Civita tensor. The $B\to P$ transition is described by the form factors $f_+(q^2)$
and $f_0(q^2)$, while the $B\to V$ transition is described by
$V(q^2)$, $A_0(q^2)$, $A_1(q^2)$ and $A_2(q^2)$.

The vacuum-to-meson matrix elements define the decay constants $f_P$
and $f_V$~\cite{Neishabouri2026}:
\begin{equation}
\begin{aligned}
\langle P(q)|\bar q_1\gamma^\mu(1-\gamma_5)q_2|0\rangle
 &=if_Pq^\mu,\\
\langle V(q,\epsilon)|\bar q_1\gamma^\mu(1-\gamma_5)q_2|0\rangle
 &=M_Vf_V\epsilon^{*\mu}.
\end{aligned}
\label{eq:meson_decay_constant_definitions}
\end{equation}

We substitute Eqs.~\eqref{eq:pseudoscalar_current_form_factors}--\eqref{eq:meson_decay_constant_definitions}
into the factorized matrix elements. We use the quark equations of motion to relate the scalar density to the
vector current and the pseudoscalar density to the axial-vector
current~\cite{AKLcoeff}. We can then evaluate each decay amplitude
numerically using the transition form factors, meson decay constants,
CKM factors and effective coefficients.

\subsection{CP-conjugate amplitudes}
Following Ref.~\cite{Fleischer1997}, we separate the two parts of the Hamiltonian in Eq.~\eqref{eq:weak_hamiltonian} as
\begin{equation}
\mathcal H_{\mathrm{eff}}=\mathcal H_b+\mathcal H_b^\dagger.
\label{eq:full_weak_hamiltonian_cp}
\end{equation}
The matrix element
between an initial meson $B$ and a final state $f$ reads
\begin{equation}
\langle f|\mathcal H_{\mathrm{eff}}|B\rangle
=\langle f|\mathcal H_b|B\rangle
+\langle f|\mathcal H_b^\dagger|B\rangle.
\label{eq:full_weak_matrix_element_cp}
\end{equation}
Only the first term contributes to $\bar B_q^0\to f$, whereas the
CP-conjugate decay is described by
\begin{equation}
\bar A(B_q^0\to\bar f)
=\langle\bar f|\mathcal H_b^\dagger|B_q^0\rangle.
\label{eq:cp_conjugate_amplitude_prescription}
\end{equation}
The four-quark operators
satisfy the following CP identity~\cite{Fleischer1997}
\begin{equation}
(\mathrm{CP})\,O_i^\dagger\,(\mathrm{CP})^\dagger=O_i.
\label{eq:cp_operator_transformation}
\end{equation}
We also transform the external meson states under CP. The identity then
relates the current matrix elements for $\mathcal H_b^\dagger$ to those
in Eqs.~\eqref{eq:pseudoscalar_current_form_factors}--\eqref{eq:meson_decay_constant_definitions},
so we can use the same form factors and decay constants for the
CP-conjugate decay.

\subsection{Two-body decay rates}
For $\bar B_q^0\to h_1h_2$, integrating the squared amplitude over the
Lorentz-invariant two-body phase space gives the partial
width~\cite{PDG,Neishabouri2026}
\begin{equation}
\Gamma(\bar B_q^0\to h_1h_2)
=\frac{p_c}{8\pi m_{B_q}^2}\sum_{\mathrm{pol}}|A_f|^2,
\qquad
p_c=\frac{\sqrt{\lambda(m_{B_q}^2,m_1^2,m_2^2)}}{2m_{B_q}}.
\label{eq:two_body_decay_width}
\end{equation}
In the $\bar B_q^0$ rest frame, the two final-state mesons have equal
and opposite three-momenta of magnitude $p_c$. We denote the mass of
$h_i$ by $m_i$ and use the K\"all\'en function
$\lambda(x,y,z)=x^2+y^2+z^2-2xy-2xz-2yz$. Replacing $A_f$ with $\bar A_{\bar f}$ gives the CP-conjugate width.

\subsection{Decay amplitudes, rates and direct CP asymmetries}

For pseudoscalar or vector pairs in $\bar B_q^0\to H^+H^-$ ($H=P,V$), the momentum in
Eq.~\eqref{eq:two_body_decay_width} is $p_H=\sqrt{M^2/4-m_H^2}$,
where $M=m_{B_q}$. The valence quark content is $b\bar q$ for $\bar B_q^0$ and $p\bar q$
for $H^+$, with $q=d,s$ and $p=u,c$. We write the CKM products as
$\lambda_j^{(q)}\equiv V_{jb}V_{jq}^*$ for $j=u,c,t$.

The effective coefficients entering these amplitudes are~\cite{AKLcoeff}
\[
a_1=C_1^{\mathrm{eff}}+\frac{C_2^{\mathrm{eff}}}{N_c^{\mathrm{eff}}},
\qquad
a_i=C_i^{\mathrm{eff}}+\frac{C_{i-1}^{\mathrm{eff}}}{N_c^{\mathrm{eff}}}
\quad (i=4,6,8,10).
\]
For the CP-conjugate decay, we obtain $\bar a_i$ by conjugating the CKM
factors in $a_i$ and retaining the strong phases, so in general
$\bar a_i\ne a_i^*$.
\subsubsection{Pseudoscalar pairs}
For pseudoscalar pairs, the amplitudes are
\begin{equation}
\begin{aligned}
A(\bar B_q^0\to P^+P^-)
={}&i\frac{G_F}{\sqrt{2}}\,f_P f_0^{B_q\to P}(m_P^2)(M^2-m_P^2)\\
&\times\Biggl\{V_{pb}V_{pq}^*a_1
-V_{tb}V_{tq}^*\left[a_4+a_{10}
+\frac{2m_P^2(a_6+a_8)}{(m_b-m_p)(m_q+m_p)}\right]\Biggr\},\\[5pt]
\bar A(B_q^0\to P^-P^+)
={}&i\frac{G_F}{\sqrt{2}}\,f_P f_0^{B_q\to P}(m_P^2)(M^2-m_P^2)\\
&\times\Biggl\{V_{pb}^*V_{pq}\bar a_1
-V_{tb}^*V_{tq}\left[\bar a_4+\bar a_{10}
+\frac{2m_P^2(\bar a_6+\bar a_8)}{(m_b-m_p)(m_q+m_p)}\right]\Biggr\}.
\end{aligned}
\label{eq:pp_factorized_amplitude}
\end{equation}
To simplify the expressions, we define
\begin{equation}
\mathcal P_P=a_4+a_{10}+R_P(a_6+a_8),
\qquad
R_P=\frac{2m_P^2}{(m_b-m_p)(m_q+m_p)}.
\label{eq:pp_penguin_chiral_factor}
\end{equation}
Its CP partner $\bar{\mathcal P}_P$ is defined by replacing each $a_i$
with $\bar a_i$. We then define
\begin{equation}
\begin{aligned}
X_P&=\lambda_p^{(q)}a_1-\lambda_t^{(q)}\mathcal P_P,\\
\bar X_P&=\lambda_p^{(q)*}\bar a_1
-\lambda_t^{(q)*}\bar{\mathcal P}_P.
\end{aligned}
\label{eq:pp_cp_coefficient_factors}
\end{equation}
Using Eq.~\eqref{eq:two_body_decay_width}, the decay and CP-conjugate rates are
\begin{equation}
\begin{aligned}
\Gamma(\bar B_q^0\to P^+P^-)
={}&\frac{\sqrt{M^2/4-m_P^2}}{8\pi M^2}\,\frac{G_F^2}{2}\,
f_P^2\bigl[f_0^{B_q\to P}(m_P^2)\bigr]^2(M^2-m_P^2)^2\\
&\times\bigl(\lambda_p^{(q)}a_1-\lambda_t^{(q)}\mathcal P_P\bigr)
\bigl(\lambda_p^{(q)*}a_1^*-\lambda_t^{(q)*}\mathcal P_P^*\bigr),\\[10pt]
\Gamma(B_q^0\to P^-P^+)
={}&\frac{\sqrt{M^2/4-m_P^2}}{8\pi M^2}\,\frac{G_F^2}{2}\,
f_P^2\bigl[f_0^{B_q\to P}(m_P^2)\bigr]^2(M^2-m_P^2)^2\\
&\times\bigl(\lambda_p^{(q)*}\bar a_1
-\lambda_t^{(q)*}\bar{\mathcal P}_P\bigr)
\bigl(\lambda_p^{(q)}\bar a_1^*
-\lambda_t^{(q)}\bar{\mathcal P}_P^*\bigr).
\end{aligned}
\label{eq:pp_decay_rates_normalization}
\end{equation}
We use the rate ordering $\Gamma_B-\Gamma_{\bar B}$ in the numerator of
the direct CP asymmetry, consistently with $C_f$ below. Thus
\begin{equation}
A_{\mathrm{CP}}(P^+P^-)
=\frac{|\bar X_P|^2-|X_P|^2}{|\bar X_P|^2+|X_P|^2}.
\label{eq:pp_direct_cp_asymmetry}
\end{equation}

\subsubsection{Vector pairs}

For $\bar B_q^0(p_1)\to V^+(p_2,\epsilon_2)V^-(p_3,\epsilon_3)$,
with $p_1=p_2+p_3$, the amplitude is
\begin{multline}
A(\bar B_q^0 \to V^+V^-)
= \frac{G_F}{\sqrt{2}}\, m_V f_V
  \bigl[\lambda_p^{(q)} a_1 - \lambda_t^{(q)}(a_4+a_{10})\bigr]
  \times\biggl\{
  \frac{2iV(m_V^2)}{M+m_V}\,
  \varepsilon^{\mu\nu\rho\sigma}\,
  \epsilon^*_{3\mu}\epsilon^*_{2\nu}\,
  p_{1\rho}p_{2\sigma}
  \\
  {}-(M+m_V)A_1(m_V^2)\,(\epsilon_2^*\!\cdot\epsilon_3^*)
  +\frac{2A_2(m_V^2)}{M+m_V}\,
  (p_1\!\cdot\epsilon_2^*)(p_1\!\cdot\epsilon_3^*)
  \biggr\}.
\label{eq:vv_factorized_amplitude}
\end{multline}
Where the form factors are evaluated
at $q^2=m_V^2$. For the CP-conjugate decay
$B_q^0(p'_1)\to V^-(p'_3,\epsilon'_3)V^+(p'_2,\epsilon'_2)$, the primed
variables denote its momenta and polarizations, with $p'_1=p'_2+p'_3$.
Applying CP to the currents and external states gives~\cite{DattaLondon2004}
\begin{multline}
\bar A(B_q^0 \to V^-V^+)
= \frac{G_F}{\sqrt{2}}\, m_V f_V
  \bigl[\lambda_p^{(q)*}\bar a_1 - \lambda_t^{(q)*}(\bar a_4+\bar a_{10})\bigr]
  \times\biggl\{
  \frac{2iV(m_V^2)}{M+m_V}\,
  \varepsilon^{\mu\nu\rho\sigma}\,
  \epsilon'^{*}_{3\mu}\epsilon'^{*}_{2\nu}\,
  p'_{1\rho}p'_{3\sigma}
  \\
  {}-(M+m_V)A_1(m_V^2)\,(\epsilon'^{*}_2\!\cdot\epsilon'^{*}_3)
  +\frac{2A_2(m_V^2)}{M+m_V}\,
  (p'_1\!\cdot\epsilon'^{*}_2)(p'_1\!\cdot\epsilon'^{*}_3)
  \biggr\}.
\label{eq:vv_cp_conjugate_factorized_amplitude}
\end{multline}
For the rates and asymmetries, define
$\mathcal P_V=a_4+a_{10}$ and
$\bar{\mathcal P}_V=\bar a_4+\bar a_{10}$, together with
\begin{equation}
\begin{aligned}
Y_V&=\lambda_p^{(q)}a_1-\lambda_t^{(q)}\mathcal P_V,\\
\bar Y_V&=\lambda_p^{(q)*}\bar a_1
-\lambda_t^{(q)*}\bar{\mathcal P}_V.
\end{aligned}
\label{eq:vv_cp_coefficient_factors}
\end{equation}
\Needspace{18\baselineskip}
\begin{samepage}
Summing over the physical final-state polarizations gives the common
mass and form-factor polynomial
\begin{equation}
\begin{aligned}
\mathcal K_V={}&A_1^2\bigl(M^4-4M^2m_V^2+12m_V^4\bigr)(M+m_V)^4\\
&-2A_1A_2M^2\bigl(M^4-6M^2m_V^2+8m_V^4\bigr)
(M+m_V)^2\\
&+M^2(M^2-4m_V^2)
\Bigl[A_2^2\bigl(M^4-4M^2m_V^2\bigr)+8m_V^4V^2\Bigr].
\end{aligned}
\end{equation}
The form factors are taken real at $q^2=m_V^2$. Using
Eq.~\eqref{eq:two_body_decay_width}, the decay and CP-conjugate rates are
\begin{equation}
\begin{aligned}
\Gamma(\bar B_q^0\to V^+V^-)
={}&\frac{\sqrt{M^2/4-m_V^2}}{8\pi M^2}\,
\frac{G_F^2 f_V^2}{8m_V^2(M+m_V)^2}\,\mathcal K_V\\
&\times\bigl(\lambda_p^{(q)}a_1-\lambda_t^{(q)}\mathcal P_V\bigr)
\bigl(\lambda_p^{(q)*}a_1^*-\lambda_t^{(q)*}\mathcal P_V^*\bigr),\\[10pt]
\Gamma(B_q^0\to V^-V^+)
={}&\frac{\sqrt{M^2/4-m_V^2}}{8\pi M^2}\,
\frac{G_F^2 f_V^2}{8m_V^2(M+m_V)^2}\,\mathcal K_V\\
&\times\bigl(\lambda_p^{(q)*}\bar a_1
-\lambda_t^{(q)*}\bar{\mathcal P}_V\bigr)
\bigl(\lambda_p^{(q)}\bar a_1^*
-\lambda_t^{(q)}\bar{\mathcal P}_V^*\bigr).
\end{aligned}
\label{eq:vv_decay_rates_normalization}
\end{equation}
\end{samepage}

The polarization-summed direct asymmetry is
\begin{equation}
A_{\mathrm{CP}}(V^+V^-)
=\frac{|\bar Y_V|^2-|Y_V|^2}{|\bar Y_V|^2+|Y_V|^2}.
\label{eq:vv_direct_cp_asymmetry}
\end{equation}
In this factorized calculation, the form factors and decay constants cancel
in the direct CP asymmetry. For pseudoscalar pairs, the asymmetry
still depends on $R_P$.

We use the inputs in Sec.~\ref{sec:input_parameters} to calculate
the partial widths and direct CP asymmetries. To obtain the
CP-averaged branching fraction, we average the two CP-conjugate
widths and multiply by the corresponding $B_q$ lifetime.

\section{Input parameters}
\label{sec:input_parameters}
\subsection{CKM parameters, quark masses and effective coefficients}
To leading order in the Wolfenstein parametrization, the CKM factors are
\begin{equation}
V_{\mathrm{CKM}}\simeq
\begin{pmatrix}
1-\lambda^2/2 & \lambda & A\lambda^3(\bar\rho-i\bar\eta)\\
-\lambda & 1-\lambda^2/2 & A\lambda^2\\
A\lambda^3(1-\bar\rho-i\bar\eta) & -A\lambda^2 & 1
\end{pmatrix}.
\label{eq:input_ckm_truncation}
\end{equation}
We use the central values of the Wolfenstein parameters $\lambda$, $A$,
$\bar\rho$ and $\bar\eta$ from the 2026 PDG review of the CKM
matrix~\cite{PDG2026CKM}, as listed in Table~\ref{tab:wolfenstein_inputs}.
Table~\ref{tab:running_quark_masses} gives the quark masses at the scale
$\mu=m_b(m_b)$~\cite{RunningMasses}. For the effective coefficients
$a_i$ and $\bar a_i$, we use the values from Ref.~\cite{AKLcoeff}.
Table~\ref{tab:akl_b_to_s} gives the coefficients for $b\to s$ and
$\bar b\to\bar s$, and Table~\ref{tab:akl_b_to_d} gives those for
$b\to d$ and $\bar b\to\bar d$.

\begingroup
\raggedbottom
\setlength{\intextsep}{11pt}
\captionsetup{skip=7pt}
\begin{table}[!tbp]
\centering
\renewcommand{\arraystretch}{1.15}
\begin{tabular}{lc}
\toprule
Parameter & Value and scan uncertainty\\
\midrule
$\lambda$ & $0.22517\pm0.00068$\\
$A$ & $0.826^{+0.017}_{-0.015}$\\
$\bar\rho$ & $0.1576\pm0.0092$\\
$\bar\eta$ & $0.3556^{+0.0073}_{-0.0071}$\\
\bottomrule
\end{tabular}
\caption{Wolfenstein parameters used in the numerical analysis.}
\label{tab:wolfenstein_inputs}
\end{table}

\begin{table}[!tbp]
\centering
\renewcommand{\arraystretch}{1.15}
\begin{tabular}{lc}
\toprule
Quark $f$ & $m_f(m_b)$ [GeV]\\
\midrule
$u$ & $0.00186^{+0.00070}_{-0.00060}$\\
$d$ & $0.00422^{+0.00174}_{-0.00171}$\\
$s$ & $0.080\pm0.022$\\
$c$ & $0.901^{+0.111}_{-0.113}$\\
$b$ & $4.200\pm0.070$\\
\bottomrule
\end{tabular}
\caption{Quark mass inputs.}
\label{tab:running_quark_masses}
\end{table}

\begin{table}[!tbp]
\centering
\small
\setlength{\tabcolsep}{4pt}
\renewcommand{\arraystretch}{1.14}
\begin{tabular}{@{}c*{6}{c}@{}}
\toprule
 & \multicolumn{2}{c}{$N_c^{\mathrm{eff}}=2$}
 & \multicolumn{2}{c}{$N_c^{\mathrm{eff}}=3$}
 & \multicolumn{2}{c}{$N_c^{\mathrm{eff}}=\infty$}\\
\cmidrule(lr){2-3}\cmidrule(lr){4-5}\cmidrule(l){6-7}
$i$ & $a_i$ & $\bar a_i$ & $a_i$ & $\bar a_i$ & $a_i$ & $\bar a_i$\\
\midrule
$1$ & $0.99$ & $0.99$ & $1.05$ & $1.05$ & $1.16$ & $1.16$\\
$2$ & $0.25$ & $0.25$ & $0.053$ & $0.053$ & $-0.33$ & $-0.33$\\
\midrule
$3$ & $-37-14\mathrm{i}$ & $-36-14\mathrm{i}$ & $48$ & $48$ & $218+29\mathrm{i}$ & $215+29\mathrm{i}$\\
$4$ & $-402-72\mathrm{i}$ & $-395-72\mathrm{i}$ & $-439-77\mathrm{i}$ & $-431-77\mathrm{i}$ & $-511-87\mathrm{i}$ & $-503-87\mathrm{i}$\\
$5$ & $-150-14\mathrm{i}$ & $-149-14\mathrm{i}$ & $-45$ & $-45$ & $165+29\mathrm{i}$ & $162+29\mathrm{i}$\\
$6$ & $-547-72\mathrm{i}$ & $-541-72\mathrm{i}$ & $-575-77\mathrm{i}$ & $-568-77\mathrm{i}$ & $-630-87\mathrm{i}$ & $-622-87\mathrm{i}$\\
$7$ & $1.3-1.3\mathrm{i}$ & $1.4-1.3\mathrm{i}$ & $0.5-1.3\mathrm{i}$ & $0.5-1.3\mathrm{i}$ & $-1.2-1.3\mathrm{i}$ & $-1.1-1.3\mathrm{i}$\\
$8$ & $4.4-0.7\mathrm{i}$ & $4.4-0.7\mathrm{i}$ & $4.6-0.4\mathrm{i}$ & $4.6-0.4\mathrm{i}$ & $5.0$ & $5.0$\\
$9$ & $-91-1.3\mathrm{i}$ & $-91-1.3\mathrm{i}$ & $-94-1.3\mathrm{i}$ & $-94-1.3\mathrm{i}$ & $-101-1.3\mathrm{i}$ & $-101-1.3\mathrm{i}$\\
$10$ & $-31-0.7\mathrm{i}$ & $-31-0.7\mathrm{i}$ & $-14-0.4\mathrm{i}$ & $-14-0.4\mathrm{i}$ & $20$ & $20$\\
\bottomrule
\end{tabular}
\caption{Effective coefficients for $b\to s$ ($a_i$) and
$\bar b\to\bar s$ ($\bar a_i$) from Ref.~\cite{AKLcoeff}.
Entries for $i=3,\ldots,10$ are in units of $10^{-4}$.}
\label{tab:akl_b_to_s}
\end{table}

\begin{table}[!tbp]
\centering
\small
\setlength{\tabcolsep}{4pt}
\renewcommand{\arraystretch}{1.14}
\begin{tabular}{@{}c*{6}{c}@{}}
\toprule
 & \multicolumn{2}{c}{$N_c^{\mathrm{eff}}=2$}
 & \multicolumn{2}{c}{$N_c^{\mathrm{eff}}=3$}
 & \multicolumn{2}{c}{$N_c^{\mathrm{eff}}=\infty$}\\
\cmidrule(lr){2-3}\cmidrule(lr){4-5}\cmidrule(l){6-7}
$i$ & $a_i$ & $\bar a_i$ & $a_i$ & $\bar a_i$ & $a_i$ & $\bar a_i$\\
\midrule
$1$ & $0.99$ & $0.99$ & $1.05$ & $1.05$ & $1.16$ & $1.16$\\
$2$ & $0.25$ & $0.25$ & $0.053$ & $0.053$ & $-0.33$ & $-0.33$\\
\midrule
$3$ & $-33-7\mathrm{i}$ & $-42-23\mathrm{i}$ & $48$ & $48$ & $208+14\mathrm{i}$ & $226+47\mathrm{i}$\\
$4$ & $-377-34\mathrm{i}$ & $-423-116\mathrm{i}$ & $-412-36\mathrm{i}$ & $-461-124\mathrm{i}$ & $-481-41\mathrm{i}$ & $-536-140\mathrm{i}$\\
$5$ & $-145-14\mathrm{i}$ & $-154-14\mathrm{i}$ & $-45$ & $-45$ & $155+14\mathrm{i}$ & $173+47\mathrm{i}$\\
$6$ & $-523-34\mathrm{i}$ & $-568-116\mathrm{i}$ & $-548-36\mathrm{i}$ & $-597-124\mathrm{i}$ & $-600-41\mathrm{i}$ & $-655-140\mathrm{i}$\\
$7$ & $1.5-1.0\mathrm{i}$ & $1.1-1.8\mathrm{i}$ & $0.7-1.0\mathrm{i}$ & $0.3-1.8\mathrm{i}$ & $-1.0-1.0\mathrm{i}$ & $-1.4-1.8\mathrm{i}$\\
$8$ & $4.5-0.5\mathrm{i}$ & $4.3-0.9\mathrm{i}$ & $4.7-0.3\mathrm{i}$ & $4.5-0.6\mathrm{i}$ & $5.0$ & $5.0$\\
$9$ & $-91-1.0\mathrm{i}$ & $-91-1.8\mathrm{i}$ & $-94-1.0\mathrm{i}$ & $-95-1.8\mathrm{i}$ & $-101-1.0\mathrm{i}$ & $-101-1.8\mathrm{i}$\\
$10$ & $-30-0.5\mathrm{i}$ & $-31-0.9\mathrm{i}$ & $-14-0.3\mathrm{i}$ & $-14-0.6\mathrm{i}$ & $20$ & $20$\\
\bottomrule
\end{tabular}
\caption{Effective coefficients for $b\to d$ ($a_i$) and
$\bar b\to\bar d$ ($\bar a_i$) from Ref.~\cite{AKLcoeff}.
Entries for $i=3,\ldots,10$ are in units of $10^{-4}$.}
\label{tab:akl_b_to_d}
\end{table}
\endgroup
\subsection{Meson masses, lifetimes and decay constants}
For the meson inputs in Table~\ref{tab:meson_inputs}, we take
the masses and lifetimes from the PDG~\cite{PDG} and the decay
constants from Ref.~\cite{Neishabouri2026}. We use the mean
lifetimes $\tau_{B^0}=(1.5116\pm0.0031)~\mathrm{ps}$ and
$\tau_{B_s^0}=(1.515\pm0.006)~\mathrm{ps}$. Throughout the calculation, we set
$G_F=1.166\times10^{-5}~\mathrm{GeV}^{-2}$ and
$\hbar=6.582119569\times10^{-25}~\mathrm{GeV\,s}$~\cite{PDG}.

\begin{table}[!tbp]
\centering
\small
\renewcommand{\arraystretch}{1.30}
\begin{tabular}{lccc}
\toprule
Meson & Mass [GeV] & Decay constant [MeV] & Lifetime [ps]\\
\midrule
$B^0$ & $5.27963\pm0.00020$ & --- & $1.5116\pm0.0031$\\
$B_s^0$ & $5.36691\pm0.00011$ & --- & $1.515\pm0.006$\\
\midrule
$\pi^\pm$ & $0.13957039\pm0.00000017$ & $130.2$ & ---\\
$K^\pm$ & $0.493677\pm0.000013$ & $155.6$ & ---\\
$D^\pm$ & $1.86955\pm0.00027$ & $203.7$ & ---\\
$D_s^\pm$ & $1.96835\pm0.00007$ & $246.0$ & ---\\
$\rho^\pm$ & $0.77511\pm0.00034$ & $218.3$ & ---\\
$K^{*\pm}$ & $0.89188\pm0.00023$ & $210$ & ---\\
$D^{*\pm}$ & $2.01027\pm0.00004$ & $245\pm20$ & ---\\
$D_s^{*\pm}$ & $2.1066\pm0.0034$ & $272\pm16$ & ---\\
\bottomrule
\end{tabular}
\caption{Meson parameters used in the calculations.}
\label{tab:meson_inputs}
\end{table}

\subsection{Transition form factors}
Table~\ref{tab:form_factor_inputs} lists the form factors at
$q^2=m_H^2$, where $H=P,V$ is the emitted meson.

\begin{table}[!htbp]
\centering
\small
\renewcommand{\arraystretch}{1.35}
\setlength{\tabcolsep}{5pt}
\begin{tabular}{lcccc}
\toprule
Transition & $f_0$ or $A_1$ & $A_2$ & $V$ & Reference\\
\midrule
$B\to\pi$ & $0.1961\pm0.0209$ & --- & --- & \cite{GKD}\\
$B_s\to K$ & $0.2980\pm0.0181$ & --- & --- & \cite{WuFF}\\
$B\to D$ & $0.6739\pm0.1226$ & --- & --- & \cite{GKD}\\
$B_s\to D_s$ & $0.3551\pm0.1000$ & --- & --- & \cite{AziziFF}\\
\midrule
$B\to\rho$ & $0.2162\pm0.0995$ & $0.1913\pm0.1111$ & $0.2792\pm0.1407$ & \cite{GKD}\\
$B_s\to K^*$ & $0.28724\pm0.01436$ & $0.29466\pm0.01473$ & $0.29561\pm0.01478$ & \cite{FaustovFF}\\
$B\to D^*$ & $0.668\pm0.047$ & $0.833\pm0.180$ & $0.859\pm0.084$ & \cite{BazavovFF}\\
$B_s\to D_s^*$ & $0.6702\pm0.0216$ & $0.8563\pm0.0711$ & $0.9720\pm0.1770$ & \cite{HarrisonFF}\\
\bottomrule
\end{tabular}
\caption{Form factors used in our calculations.}
\label{tab:form_factor_inputs}
\end{table}
\FloatBarrier

\section{Numerical results}
Using the expressions derived and the numerical inputs in
Sec.~\ref{sec:input_parameters}, we obtain the following results
for the CP-averaged branching fractions and direct CP asymmetries.

\subsection{Branching fractions}
\begin{figure*}[p]
\centering
\begingroup
\newlength{\BRforestwidth}
\newlength{\BRforestheight}
\setlength{\BRforestwidth}{\textwidth}
\setlength{\BRforestheight}{1.16176471\BRforestwidth}
\ifdim\BRforestheight>0.75\textheight
  \setlength{\BRforestheight}{0.75\textheight}
  \setlength{\BRforestwidth}{0.86075949\BRforestheight}
\fi
\begin{tikzpicture}[inner sep=0pt]
\node[anchor=south west,inner sep=0pt] (BRimage) at (0,0)
{\includegraphics[width=\BRforestwidth]{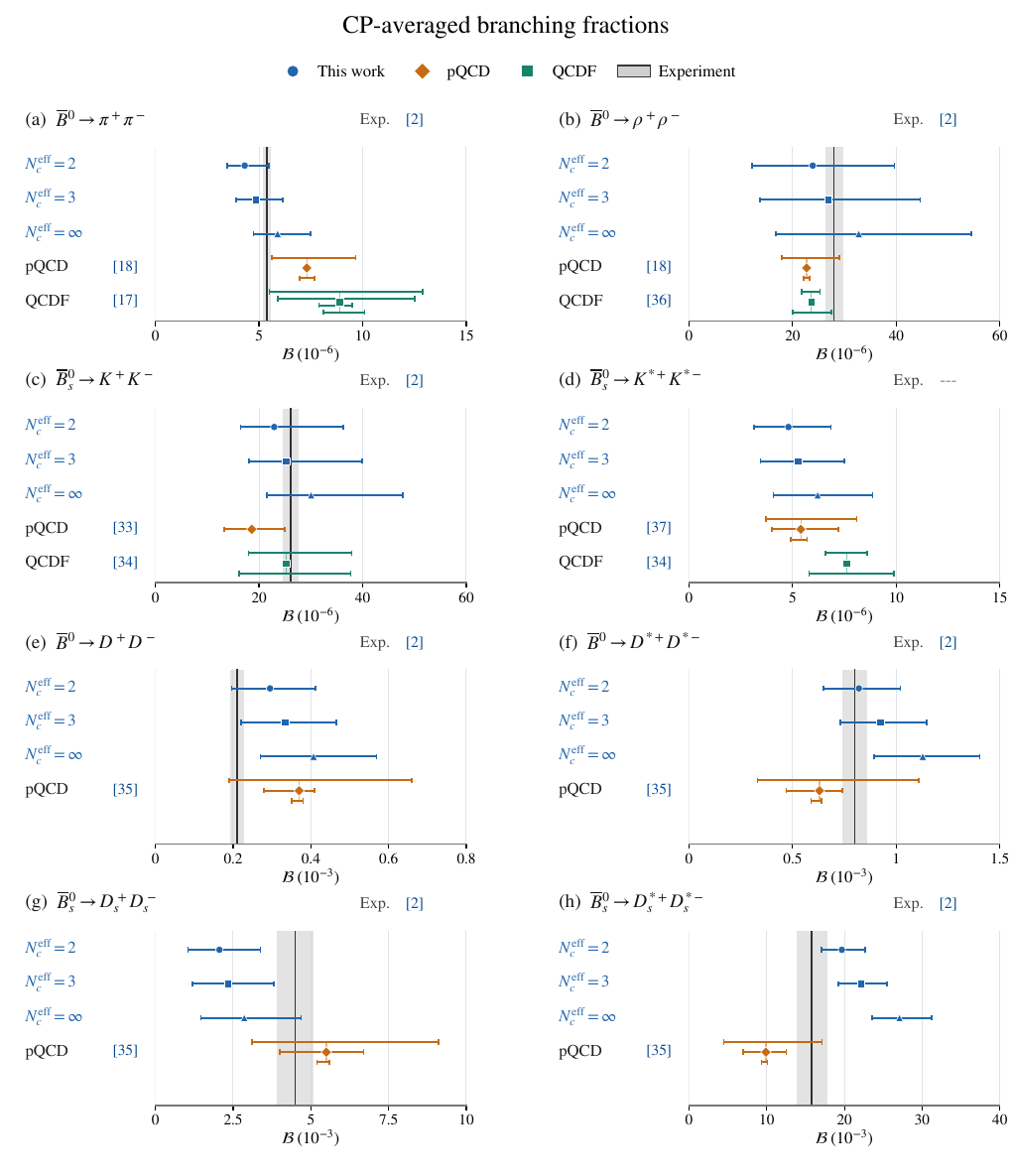}};
\begin{scope}[x={(BRimage.south east)},y={(BRimage.north west)}]
\node[anchor=south west,inner sep=0pt] at (0.11037927,0.76518850) {\href{https://arxiv.org/pdf/2207.04190v3\#page=37}{\phantom{\rule{0.02722631\BRforestwidth}{0.01396141\BRforestheight}}}};
\node[anchor=south west,inner sep=0pt] at (0.11037927,0.73618494) {\href{https://arxiv.org/pdf/hep-ph/0308039v2\#page=53}{\phantom{\rule{0.02704248\BRforestwidth}{0.01396141\BRforestheight}}}};
\node[anchor=south west,inner sep=0pt] at (0.63763267,0.76518850) {\href{https://arxiv.org/pdf/2207.04190v3\#page=42}{\phantom{\rule{0.02722631\BRforestwidth}{0.01396141\BRforestheight}}}};
\node[anchor=south west,inner sep=0pt] at (0.63763267,0.73618494) {\href{https://arxiv.org/pdf/hep-ph/0612290v2\#page=15}{\phantom{\rule{0.02704248\BRforestwidth}{0.01396141\BRforestheight}}}};
\node[anchor=south west,inner sep=0pt] at (0.11037927,0.54291577) {\href{https://arxiv.org/pdf/1906.01442v2\#page=11}{\phantom{\rule{0.02704248\BRforestwidth}{0.01396141\BRforestheight}}}};
\node[anchor=south west,inner sep=0pt] at (0.11037927,0.51391221) {\href{https://arxiv.org/pdf/0910.5237v1\#page=14}{\phantom{\rule{0.02704248\BRforestwidth}{0.01396141\BRforestheight}}}};
\node[anchor=south west,inner sep=0pt] at (0.63763267,0.54291577) {\href{https://arxiv.org/pdf/1501.00784v2\#page=21}{\phantom{\rule{0.02704248\BRforestwidth}{0.01396141\BRforestheight}}}};
\node[anchor=south west,inner sep=0pt] at (0.63763267,0.51391221) {\href{https://arxiv.org/pdf/0910.5237v1\#page=28}{\phantom{\rule{0.02704248\BRforestwidth}{0.01396141\BRforestheight}}}};
\node[anchor=south west,inner sep=0pt] at (0.11037927,0.32064304) {\href{https://arxiv.org/pdf/0910.1424v2\#page=14}{\phantom{\rule{0.02704248\BRforestwidth}{0.01396141\BRforestheight}}}};
\node[anchor=south west,inner sep=0pt] at (0.63763267,0.32064304) {\href{https://arxiv.org/pdf/0910.1424v2\#page=15}{\phantom{\rule{0.02704248\BRforestwidth}{0.01396141\BRforestheight}}}};
\node[anchor=south west,inner sep=0pt] at (0.11037927,0.09837031) {\href{https://arxiv.org/pdf/0910.1424v2\#page=14}{\phantom{\rule{0.02704248\BRforestwidth}{0.01396141\BRforestheight}}}};
\node[anchor=south west,inner sep=0pt] at (0.63763267,0.09837031) {\href{https://arxiv.org/pdf/0910.1424v2\#page=15}{\phantom{\rule{0.02704248\BRforestwidth}{0.01396141\BRforestheight}}}};
\node[anchor=south west,inner sep=0pt] at (0.39972536,0.89012096) {\href{https://pdg.lbl.gov/2026/listings/rpp2026-list-B-zero.pdf\#page=19}{\phantom{\rule{0.01968954\BRforestwidth}{0.01394163\BRforestheight}}}};
\node[anchor=south west,inner sep=0pt] at (0.92697876,0.89012096) {\href{https://pdg.lbl.gov/2026/listings/rpp2026-list-B-zero.pdf\#page=20}{\phantom{\rule{0.01968954\BRforestwidth}{0.01394163\BRforestheight}}}};
\node[anchor=south west,inner sep=0pt] at (0.39972536,0.66784823) {\href{https://pdg.lbl.gov/2026/listings/rpp2026-list-Bs-zero.pdf\#page=18}{\phantom{\rule{0.01968954\BRforestwidth}{0.01394163\BRforestheight}}}};
\node[anchor=south west,inner sep=0pt] at (0.39972536,0.44557550) {\href{https://pdg.lbl.gov/2026/listings/rpp2026-list-B-zero.pdf\#page=10}{\phantom{\rule{0.01968954\BRforestwidth}{0.01394163\BRforestheight}}}};
\node[anchor=south west,inner sep=0pt] at (0.92697876,0.44557550) {\href{https://pdg.lbl.gov/2026/listings/rpp2026-list-B-zero.pdf\#page=13}{\phantom{\rule{0.01968954\BRforestwidth}{0.01394163\BRforestheight}}}};
\node[anchor=south west,inner sep=0pt] at (0.39972536,0.22330277) {\href{https://pdg.lbl.gov/2026/listings/rpp2026-list-Bs-zero.pdf\#page=15}{\phantom{\rule{0.01968954\BRforestwidth}{0.01394163\BRforestheight}}}};
\node[anchor=south west,inner sep=0pt] at (0.92697876,0.22330277) {\href{https://pdg.lbl.gov/2026/listings/rpp2026-list-Bs-zero.pdf\#page=15}{\phantom{\rule{0.01968954\BRforestwidth}{0.01394163\BRforestheight}}}};
\end{scope}
\end{tikzpicture}
\endgroup
\caption{CP-averaged branching fractions for the selected $B_{(s)}$ decay modes, comparing this work at $N_c^{\rm eff}=2,3,\infty$ with pQCD, QCDF and experiment. Shaded bands indicate the quoted experimental uncertainties. Vertically offset error bars represent separate uncertainty components in the order quoted in the corresponding reference. Vector-vector rates include all polarizations.}
\label{fig:brforest}
\end{figure*}

Table~\ref{tab:brcomparison} lists the CP-averaged branching fractions,
which are also shown in Figure~\ref{fig:brforest}. In all eight channels,
the branching fraction increases as $N_c^{\mathrm{eff}}$ increases.
As $N_c^{\mathrm{eff}}$ varies from $2$ to $\infty$, the increase in
the predicted branching fractions ranges from $29.4\%$ for
$\bar B_s^0\to K^{*+}K^{*-}$ to $38.8\%$ for
$\bar B_s^0\to D_s^+D_s^-$, using the central values in each channel. The size of the relative change reflects how sensitive each branching
fraction is to the modelled contribution of the second term in
Eq.~\eqref{eq:colour_current_decomposition}. So this sensitivity is
greatest for $\bar B_s^0\to D_s^+D_s^-$ and smallest for
$\bar B_s^0\to K^{*+}K^{*-}$.

Experimental branching fractions are available for seven of the eight
channels in Table~\ref{tab:brcomparison}. In every measured channel,
our predicted interval overlaps the experimental interval for at least
one choice of $N_c^{\mathrm{eff}}$. For $\bar B^0\to\pi^+\pi^-$,
$\bar B_s^0\to K^+K^-$ and $\bar B^0\to\rho^+\rho^-$, the agreement
holds for all three choices. For the remaining channel,
$\bar B_s^0\to K^{*+}K^{*-}$, we obtain
$(5.26^{+2.25}_{-1.81})\times10^{-6}$ at $N_c^{\mathrm{eff}}=3$.
This interval overlaps both the pQCD and QCDF ranges and a future measurement can test this range.

Compared with other calculations, our results do well in several measured channels. For $\bar B_s^0\to K^+K^-$, our central value at
$N_c^{\mathrm{eff}}=3$ nearly coincides with the QCDF result. For
$\bar B^0\to\pi^+\pi^-$ and $\bar B^0\to\rho^+\rho^-$, our central
values at the same $N_c^{\mathrm{eff}}$ are closer to experiment than
either the pQCD or the QCDF values. This is also the case for
$\bar B^0\to D^{*+}D^{*-}$ when compared with pQCD.

The agreement in the double-charm channels is of particular interest.
Naive factorization has a firmer theoretical basis when the emitted
meson is light and energetic than when it is a charmed
meson~\cite{BBNS2000}. With generalized naive factorization and the effective coefficients of
Ref.~\cite{AKLcoeff}, the single choice $N_c^{\mathrm{eff}}=2$ gives
predicted intervals that overlap the data in six of the seven measured
channels. Among the four double-charm channels, the exception is
$\bar B_s^0\to D_s^+D_s^-$, which lies below the data. For
$\bar B^0\to D^{*+}D^{*-}$ at this value, the central value is just
$2.5\%$ above the measurement. The same framework that reproduces the
light-meson branching fractions is thus also consistent with the data in
three of the four decays into two charmed mesons.

\begin{table}[!htbp]
\centering

\begingroup
\small
\renewcommand{\arraystretch}{1.35}
\setlength{\tabcolsep}{5pt}
\textbf{(a) Present work and experiment}\par\vspace{1mm}
\begin{adjustbox}{max width=\textwidth}
\begin{tabular}{@{}lccccc@{}}
\toprule
& & \multicolumn{3}{c}{This work} & \\
\cmidrule(lr){3-5}
Decay & Units & $N_c^{\rm eff}=2$ & $N_c^{\rm eff}=3$ & $N_c^{\rm eff}=\infty$ & Experiment\\
\midrule
$\Bbar^0\to\pi^+\pi^-$ & $10^{-6}$ & $4.31^{+1.17}_{-0.85}$ & $4.84^{+1.31}_{-0.96}$ & $5.90^{+1.60}_{-1.17}$ & \brref{2}{https://pdg.lbl.gov/2026/listings/rpp2026-list-B-zero.pdf\#page=19}{5.37\pm0.20}\\[2pt]
$\Bbar_s^0\to K^+K^-$ & $10^{-6}$ & $22.93^{+13.39}_{-6.46}$ & $25.21^{+14.75}_{-7.11}$ & $30.06^{+17.66}_{-8.50}$ & \brref{2}{https://pdg.lbl.gov/2026/listings/rpp2026-list-Bs-zero.pdf\#page=18}{26.1\pm1.6}\\[2pt]
$\Bbar^0\to D^+D^-$ & $10^{-3}$ & $0.295^{+0.117}_{-0.099}$ & $0.333^{+0.132}_{-0.112}$ & $0.407^{+0.162}_{-0.137}$ & \brref{2}{https://pdg.lbl.gov/2026/listings/rpp2026-list-B-zero.pdf\#page=10}{0.211\pm0.018}\\[2pt]
$\Bbar_s^0\to D_s^+D_s^-$ & $10^{-3}$ & $2.06^{+1.32}_{-1.01}$ & $2.33^{+1.49}_{-1.14}$ & $2.86^{+1.83}_{-1.40}$ & \brref{2}{https://pdg.lbl.gov/2026/listings/rpp2026-list-Bs-zero.pdf\#page=15}{4.5\pm0.6}\\[2pt]
$\Bbar^0\to\rho^+\rho^-$ & $10^{-6}$ & $23.88^{+15.80}_{-11.67}$ & $26.86^{+17.77}_{-13.12}$ & $32.77^{+21.68}_{-16.02}$ & \brref{2}{https://pdg.lbl.gov/2026/listings/rpp2026-list-B-zero.pdf\#page=20}{28.0\pm1.7}\\[2pt]
$\Bbar_s^0\to K^{*+}K^{*-}$ & $10^{-6}$ & $4.80^{+2.05}_{-1.66}$ & $5.26^{+2.25}_{-1.81}$ & $6.21^{+2.65}_{-2.14}$ & ---\\[2pt]
$\Bbar^0\to D^{*+}D^{*-}$ & $10^{-3}$ & $0.820^{+0.200}_{-0.170}$ & $0.923^{+0.225}_{-0.191}$ & $1.128^{+0.275}_{-0.234}$ & \brref{2}{https://pdg.lbl.gov/2026/listings/rpp2026-list-B-zero.pdf\#page=13}{0.800\pm0.060}\\[2pt]
$\Bbar_s^0\to D_s^{*+}D_s^{*-}$ & $10^{-3}$ & $19.67^{+2.97}_{-2.59}$ & $22.16^{+3.34}_{-2.91}$ & $27.09^{+4.09}_{-3.56}$ & \brref{2}{https://pdg.lbl.gov/2026/listings/rpp2026-list-Bs-zero.pdf\#page=15}{15.8\pm2.0}\\[2pt]
\bottomrule
\end{tabular}
\end{adjustbox}

\vspace{4mm}
\textbf{(b) Other theoretical predictions}\par\vspace{1mm}
\begin{adjustbox}{max width=\textwidth}
\begin{tabular}{@{}lccc@{}}
\toprule
Decay & Units & pQCD & QCDF\\
\midrule
$\Bbar^0\to\pi^+\pi^-$ & $10^{-6}$ & \brref{18}{https://arxiv.org/pdf/2207.04190v3\#page=37}{7.31^{+2.35+0.38}_{-1.68-0.36}} & \brref{17}{https://arxiv.org/pdf/hep-ph/0308039v2\#page=53}{8.9^{+4.0+3.6+0.6+1.2}_{-3.4-3.0-1.0-0.8}}\\[2pt]
$\Bbar_s^0\to K^+K^-$ & $10^{-6}$ & \brref{33}{https://arxiv.org/pdf/1906.01442v2\#page=11}{18.6^{+6.4}_{-5.3}} & \brref{34}{https://arxiv.org/pdf/0910.5237v1\#page=14}{25.2^{+12.7+12.5}_{-7.2-9.1}}\\[2pt]
$\Bbar^0\to D^+D^-$ & $10^{-3}$ & \brref{35}{https://arxiv.org/pdf/0910.1424v2\#page=14}{0.37^{+0.29+0.04+0.01}_{-0.18-0.09-0.02}} & ---\\[2pt]
$\Bbar_s^0\to D_s^+D_s^-$ & $10^{-3}$ & \brref{35}{https://arxiv.org/pdf/0910.1424v2\#page=14}{5.5^{+3.6+1.2+0.1}_{-2.4-1.5-0.3}} & ---\\[2pt]
$\Bbar^0\to\rho^+\rho^-$ & $10^{-6}$ & \brref{18}{https://arxiv.org/pdf/2207.04190v3\#page=42}{22.7^{+6.3+0.6}_{-4.8-0.6}} & \brref{36}{https://arxiv.org/pdf/hep-ph/0612290v2\#page=15}{23.6^{+1.7+3.9}_{-1.9-3.6}}\\[2pt]
$\Bbar_s^0\to K^{*+}K^{*-}$ & $10^{-6}$ & \brref{37}{https://arxiv.org/pdf/1501.00784v2\#page=21}{5.4^{+2.7+1.8+0.3}_{-1.7-1.4-0.5}} & \brref{34}{https://arxiv.org/pdf/0910.5237v1\#page=28}{7.6^{+1.0+2.3}_{-1.0-1.8}}\\[2pt]
$\Bbar^0\to D^{*+}D^{*-}$ & $10^{-3}$ & \brref{35}{https://arxiv.org/pdf/0910.1424v2\#page=15}{0.63^{+0.48+0.11+0.01}_{-0.30-0.16-0.04}} & ---\\[2pt]
$\Bbar_s^0\to D_s^{*+}D_s^{*-}$ & $10^{-3}$ & \brref{35}{https://arxiv.org/pdf/0910.1424v2\#page=15}{9.9^{+7.2+2.6+0.19}_{-5.4-2.9-0.56}} & ---\\[2pt]
\bottomrule
\end{tabular}
\end{adjustbox}
\par\vspace{1mm}

\endgroup
\caption{CP-averaged branching fractions for the selected $B_{(s)}$ decays, compared with experiment and other theoretical approaches. Vector-vector rates include all polarizations.}
\label{tab:brcomparison}
\end{table}

\FloatBarrier

\FloatBarrier
\subsection{Direct CP asymmetries}
\begin{figure*}[p]
\centering
\begingroup
\newlength{\ACPforestPPwidth}
\newlength{\ACPforestPPheight}
\setlength{\ACPforestPPwidth}{\textwidth}
\setlength{\ACPforestPPheight}{1.13235294\ACPforestPPwidth}
\ifdim\ACPforestPPheight>0.72\textheight
\setlength{\ACPforestPPheight}{0.72\textheight}
\setlength{\ACPforestPPwidth}{0.88311688\ACPforestPPheight}
\fi
\begin{tikzpicture}[inner sep=0pt]
\node[anchor=south west,inner sep=0pt] (ACPimagePP) at (0,0)
{\includegraphics[width=\ACPforestPPwidth]{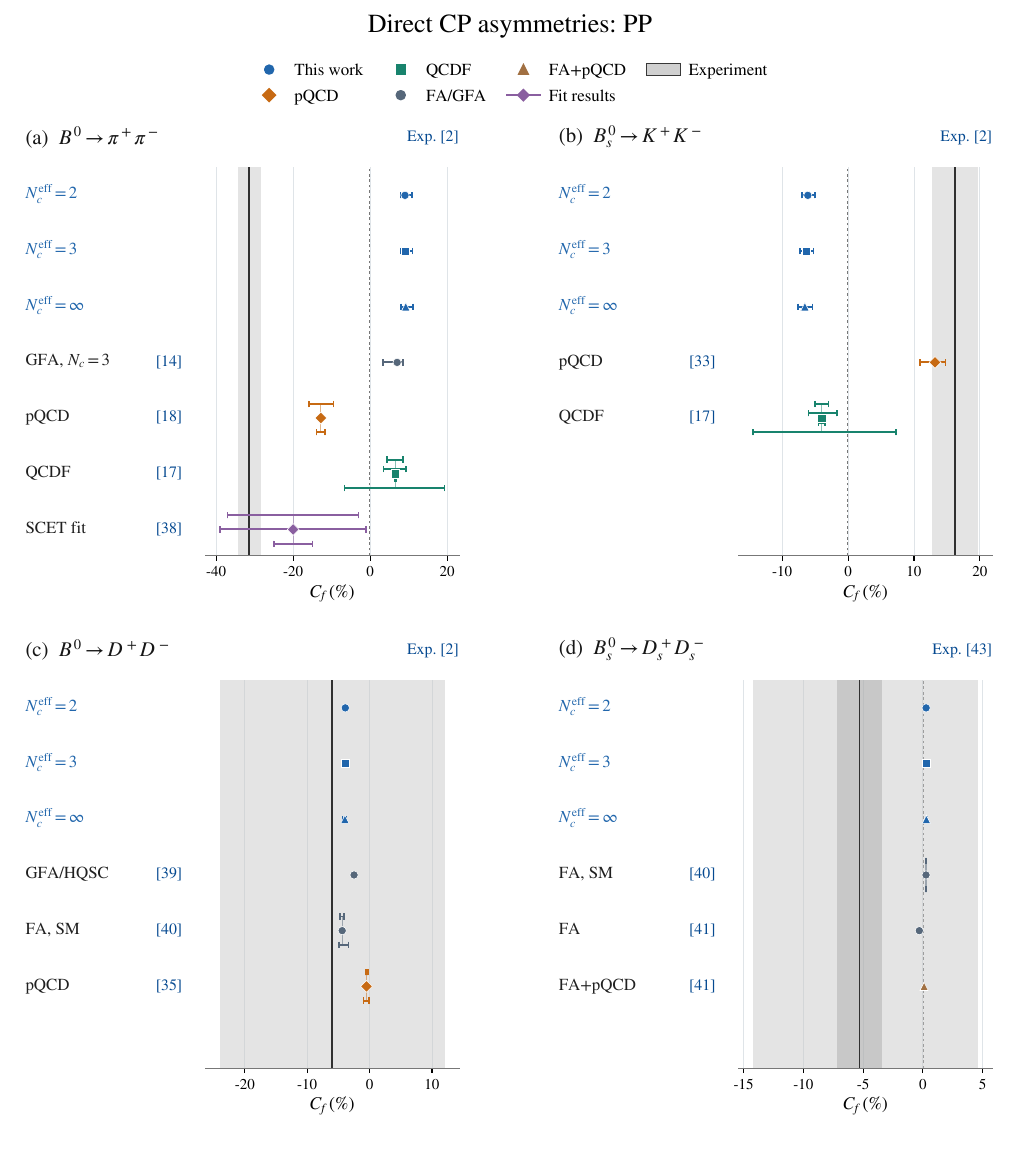}};
\begin{scope}[x={(ACPimagePP.south east)},y={(ACPimagePP.north west)}]
\node[anchor=south west,inner sep=0pt] at (0.15221546,0.67908717) {\href{https://arxiv.org/pdf/hep-ph/9805403v1\#page=13}{\phantom{\rule{0.02759395\ACPforestPPwidth}{0.01430375\ACPforestPPheight}}}};
\node[anchor=south west,inner sep=0pt] at (0.15239929,0.63086975) {\href{https://arxiv.org/pdf/2207.04190v3\#page=38}{\phantom{\rule{0.02741013\ACPforestPPwidth}{0.01430375\ACPforestPPheight}}}};
\node[anchor=south west,inner sep=0pt] at (0.15239929,0.58265233) {\href{https://arxiv.org/pdf/hep-ph/0308039v2\#page=53}{\phantom{\rule{0.02741013\ACPforestPPwidth}{0.01430375\ACPforestPPheight}}}};
\node[anchor=south west,inner sep=0pt] at (0.15239929,0.53443492) {\href{https://arxiv.org/pdf/hep-ph/0601214v4\#page=14}{\phantom{\rule{0.02741013\ACPforestPPwidth}{0.01430375\ACPforestPPheight}}}};
\node[anchor=south west,inner sep=0pt] at (0.67528718,0.67908717) {\href{https://arxiv.org/pdf/1906.01442v2\#page=14}{\phantom{\rule{0.02741013\ACPforestPPwidth}{0.01430375\ACPforestPPheight}}}};
\node[anchor=south west,inner sep=0pt] at (0.67528718,0.63086975) {\href{https://arxiv.org/pdf/hep-ph/0308039v2\#page=67}{\phantom{\rule{0.02741013\ACPforestPPwidth}{0.01430375\ACPforestPPheight}}}};
\node[anchor=south west,inner sep=0pt] at (0.15239929,0.23529406) {\href{https://arxiv.org/pdf/hep-ph/0507295v2\#page=14}{\phantom{\rule{0.02741013\ACPforestPPwidth}{0.01430375\ACPforestPPheight}}}};
\node[anchor=south west,inner sep=0pt] at (0.15221546,0.18707665) {\href{https://arxiv.org/pdf/1008.4987v1\#page=11}{\phantom{\rule{0.02759395\ACPforestPPwidth}{0.01430375\ACPforestPPheight}}}};
\node[anchor=south west,inner sep=0pt] at (0.15239929,0.13885923) {\href{https://arxiv.org/pdf/0910.1424v2\#page=14}{\phantom{\rule{0.02741013\ACPforestPPwidth}{0.01430375\ACPforestPPheight}}}};
\node[anchor=south west,inner sep=0pt] at (0.67510335,0.23529406) {\href{https://arxiv.org/pdf/1008.4987v1\#page=13}{\phantom{\rule{0.02759395\ACPforestPPwidth}{0.01430375\ACPforestPPheight}}}};
\node[anchor=south west,inner sep=0pt] at (0.67510335,0.18707665) {\href{https://arxiv.org/pdf/1106.3003v4\#page=18}{\phantom{\rule{0.02759395\ACPforestPPwidth}{0.01430375\ACPforestPPheight}}}};
\node[anchor=south west,inner sep=0pt] at (0.67510335,0.13885923) {\href{https://arxiv.org/pdf/1106.3003v4\#page=18}{\phantom{\rule{0.02759395\ACPforestPPwidth}{0.01430375\ACPforestPPheight}}}};
\node[anchor=south west,inner sep=0pt] at (0.39890704,0.87309812) {\href{https://pdg.lbl.gov/2026/listings/rpp2026-list-B-zero.pdf\#page=232}{\phantom{\rule{0.05222631\ACPforestPPwidth}{0.01430375\ACPforestPPheight}}}};
\node[anchor=south west,inner sep=0pt] at (0.92179493,0.87309812) {\href{https://pdg.lbl.gov/2026/listings/rpp2026-list-Bs-zero.pdf\#page=79}{\phantom{\rule{0.05222631\ACPforestPPwidth}{0.01430375\ACPforestPPheight}}}};
\node[anchor=south west,inner sep=0pt] at (0.39890704,0.42930502) {\href{https://pdg.lbl.gov/2026/listings/rpp2026-list-B-zero.pdf\#page=218}{\phantom{\rule{0.05222631\ACPforestPPwidth}{0.01430375\ACPforestPPheight}}}};
\node[anchor=south west,inner sep=0pt] at (0.91389052,0.42930502) {\href{https://arxiv.org/pdf/2409.03009v2\#page=15}{\phantom{\rule{0.06013072\ACPforestPPwidth}{0.01430375\ACPforestPPheight}}}};
\end{scope}
\end{tikzpicture}
\endgroup
\caption{Direct CP asymmetries $C_f$ (\%) for pseudoscalar pairs. Offset bars show the published uncertainty components separately; points without bars have no quoted interval. In panel (d), the light and dark grey bands show the statistical
and systematic uncertainties, respectively, on the experimental
value of $C_f$ derived from Ref.~\cite{LHCb2025CP}.}
\label{fig:acpforest}
\end{figure*}

\begin{figure*}[p]

\centering
\begingroup
\newlength{\ACPforestVVwidth}
\newlength{\ACPforestVVheight}
\setlength{\ACPforestVVwidth}{\textwidth}
\setlength{\ACPforestVVheight}{1.13235294\ACPforestVVwidth}
\ifdim\ACPforestVVheight>0.72\textheight
\setlength{\ACPforestVVheight}{0.72\textheight}
\setlength{\ACPforestVVwidth}{0.88311688\ACPforestVVheight}
\fi
\begin{tikzpicture}[inner sep=0pt]
\node[anchor=south west,inner sep=0pt] (ACPimageVV) at (0,0)
{\includegraphics[width=\ACPforestVVwidth]{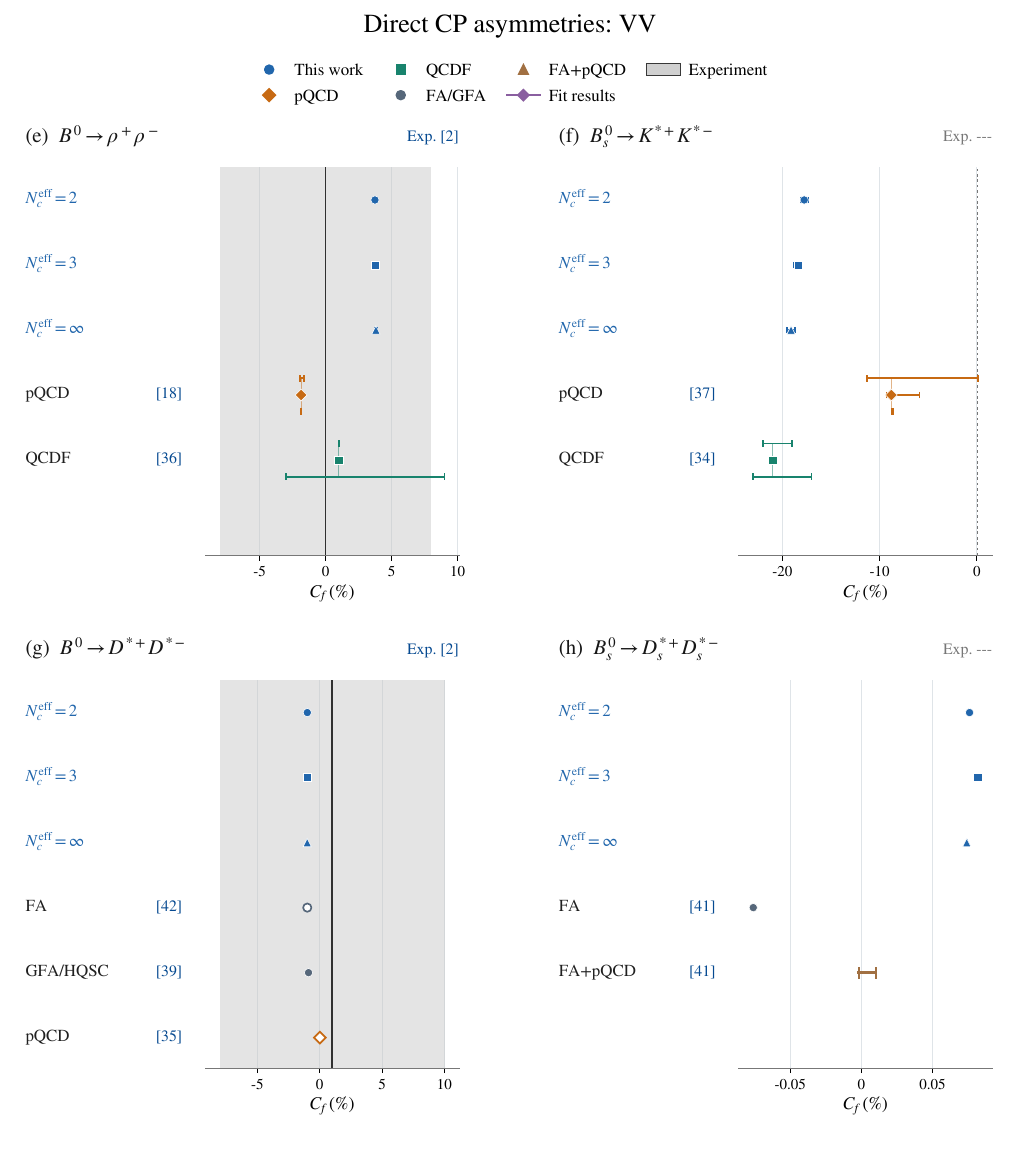}};
\begin{scope}[x={(ACPimageVV.south east)},y={(ACPimageVV.north west)}]
\node[anchor=south west,inner sep=0pt] at (0.15239929,0.65083191) {\href{https://arxiv.org/pdf/2207.04190v3\#page=43}{\phantom{\rule{0.02741013\ACPforestVVwidth}{0.01430375\ACPforestVVheight}}}};
\node[anchor=south west,inner sep=0pt] at (0.15239929,0.59454156) {\href{https://arxiv.org/pdf/hep-ph/0612290v2\#page=15}{\phantom{\rule{0.02741013\ACPforestVVwidth}{0.01430375\ACPforestVVheight}}}};
\node[anchor=south west,inner sep=0pt] at (0.67528718,0.65083191) {\href{https://arxiv.org/pdf/1501.00784v2\#page=22}{\phantom{\rule{0.02741013\ACPforestVVwidth}{0.01430375\ACPforestVVheight}}}};
\node[anchor=south west,inner sep=0pt] at (0.67510335,0.59454156) {\href{https://arxiv.org/pdf/0910.5237v1\#page=30}{\phantom{\rule{0.02759395\ACPforestVVwidth}{0.01430375\ACPforestVVheight}}}};
\node[anchor=south west,inner sep=0pt] at (0.15221546,0.20703880) {\href{https://arxiv.org/pdf/hep-ph/9907455v2\#page=9}{\phantom{\rule{0.02759395\ACPforestVVwidth}{0.01430375\ACPforestVVheight}}}};
\node[anchor=south west,inner sep=0pt] at (0.15239929,0.15074845) {\href{https://arxiv.org/pdf/hep-ph/0507295v2\#page=14}{\phantom{\rule{0.02741013\ACPforestVVwidth}{0.01430375\ACPforestVVheight}}}};
\node[anchor=south west,inner sep=0pt] at (0.15239929,0.09445811) {\href{https://arxiv.org/pdf/0910.1424v2\#page=16}{\phantom{\rule{0.02741013\ACPforestVVwidth}{0.01430375\ACPforestVVheight}}}};
\node[anchor=south west,inner sep=0pt] at (0.67510335,0.20703880) {\href{https://arxiv.org/pdf/1106.3003v4\#page=18}{\phantom{\rule{0.02759395\ACPforestVVwidth}{0.01430375\ACPforestVVheight}}}};
\node[anchor=south west,inner sep=0pt] at (0.67510335,0.15074845) {\href{https://arxiv.org/pdf/1106.3003v4\#page=18}{\phantom{\rule{0.02759395\ACPforestVVwidth}{0.01430375\ACPforestVVheight}}}};
\node[anchor=south west,inner sep=0pt] at (0.39890704,0.87309812) {\href{https://pdg.lbl.gov/2026/listings/rpp2026-list-B-zero.pdf\#page=236}{\phantom{\rule{0.05222631\ACPforestVVwidth}{0.01430375\ACPforestVVheight}}}};
\node[anchor=south west,inner sep=0pt] at (0.39890704,0.42930502) {\href{https://pdg.lbl.gov/2026/listings/rpp2026-list-B-zero.pdf\#page=214}{\phantom{\rule{0.05222631\ACPforestVVwidth}{0.01430375\ACPforestVVheight}}}};
\end{scope}
\end{tikzpicture}
\endgroup
\caption{Direct CP asymmetries $C_f$ (\%) for vector pairs. Offset bars show the published uncertainty components separately. Open markers denote approximate source estimates; points without bars have no quoted interval. The FA+pQCD segment in panel (h) is a published range without an assigned central value or confidence level.}
\label{fig:acpforestvv}
\end{figure*}

Table~\ref{tab:cpcomparison} lists our predictions for the direct CP
asymmetries $C_f$, together with the available measurements and the
pQCD and QCDF results. Figures~\ref{fig:acpforest}
and~\ref{fig:acpforestvv} show these comparisons for pseudoscalar
and vector pairs, respectively, and include additional predictions
from Refs.~\cite{AKLCP,WZ,CGW,LuSM,CFKW,Xing}.

We obtain a nonzero asymmetry in all eight channels, with the same
sign in each channel for all three choices of $N_c^{\mathrm{eff}}$.
Changing $N_c^{\mathrm{eff}}$ from $2$ to $\infty$ has its largest
effect in $B_s^0\to K^{*+}K^{*-}$, where $C_f$ changes from
$-17.76\%$ to $-19.12\%$, a shift of $1.36$ percentage points.
In every other channel the shift is less than $0.5$ percentage points.

Experimental results are available for six channels. For
$B^0\to D^+D^-$ and $B_s^0\to D_s^+D_s^-$, our predictions lie
within the experimental ranges for all three colour choices. At
$N_c^{\mathrm{eff}}=3$, we obtain $-3.92\%$ and $+0.29\%$,
respectively, close to the Standard Model values of $-4.4\%$ and
$+0.26\%$ reported by L\"u et al.~\cite{LuSM}. Our predictions
for $B^0\to\rho^+\rho^-$ and $B^0\to D^{*+}D^{*-}$ also fall
within the quoted experimental ranges for all three colour choices. For $B_s^0\to K^{*+}K^{*-}$, we predict the largest asymmetry in
magnitude among the eight channels,
$C_f=(-18.40^{+0.40}_{-0.42})\%$ at $N_c^{\mathrm{eff}}=3$.
All three approaches give a negative central value. Our result lies
within the quoted QCDF range and is closer to its central value of
$-21\%$ than to the pQCD value of $-8.8\%$. A measurement of this
channel would test both the sign and the size of the predicted
asymmetry. For the other channel without a measurement in
Table~\ref{tab:cpcomparison}, $B_s^0\to D_s^{*+}D_s^{*-}$, we
predict a much smaller asymmetry of about $+0.08\%$. Our quoted
uncertainties reflect the variation of the numerical inputs with
the effective coefficients held fixed and therefore exclude the
uncertainty in the penguin strong phases.

For $\pi^+\pi^-$ and $K^+K^-$, the CP-averaged branching fractions
agree with experiment for all three colour choices, but the predicted
direct asymmetries have the opposite signs to those measured. At
$N_c^{\mathrm{eff}}=3$, we obtain $+9.07\%$ and $-6.39\%$,
respectively, compared with the measured $(-31.4\pm3.0)\%$ and
$(+16.2\pm3.5)\%$; our signs agree with QCDF, while pQCD gives
the measured signs in both channels. The sign differences persist
throughout our colour scan and point to the relative strong phases
in the interfering amplitudes as an ingredient to re-examine.

\begin{table}[!htbp]
\centering

\begingroup
\small
\renewcommand{\arraystretch}{1.30}
\setlength{\tabcolsep}{4pt}
\textbf{(a) Present work and experiment}\par\vspace{1mm}
\begin{adjustbox}{max width=\textwidth}
\begin{tabular}{@{}lcccc@{}}
\toprule
& \multicolumn{3}{c}{This work} & \\
\cmidrule(lr){2-4}
Decay & $N_c^{\rm eff}=2$ & $N_c^{\rm eff}=3$ & $N_c^{\rm eff}=\infty$ & Experiment\\
\midrule
$B^0\to\pi^+\pi^-$ & $+9.04^{+1.88}_{-1.18}$ & $+9.07^{+1.90}_{-1.19}$ & $+9.24^{+1.94}_{-1.22}$ & \brref{2}{https://pdg.lbl.gov/2026/listings/rpp2026-list-B-zero.pdf\#page=232}{-31.4\pm3.0}\\[3pt]
$B_s^0\to K^+K^-$ & $-6.12^{+1.08}_{-0.93}$ & $-6.39^{+1.12}_{-0.96}$ & $-6.57^{+1.15}_{-1.00}$ & \brref{2}{https://pdg.lbl.gov/2026/listings/rpp2026-list-Bs-zero.pdf\#page=79}{+16.2\pm3.5}\\[3pt]
$B^0\to D^+D^-$ & $-3.904^{+0.278}_{-0.384}$ & $-3.916^{+0.279}_{-0.386}$ & $-3.969^{+0.282}_{-0.390}$ & \brref{2}{https://pdg.lbl.gov/2026/listings/rpp2026-list-B-zero.pdf\#page=218}{-6.0\pm18.0}\\[3pt]
$B_s^0\to D_s^+D_s^-$ & $+0.2693^{+0.0226}_{-0.0168}$ & $+0.2935^{+0.0248}_{-0.0183}$ & $+0.2907^{+0.0253}_{-0.0187}$ & \brref{43}{https://arxiv.org/pdf/2409.03009v2\#page=15}{-5.3^{+9.9+1.9}_{-8.9-1.9}\,}\\[3pt]
$B^0\to\rho^+\rho^-$ & $+3.734^{+0.084}_{-0.086}$ & $+3.738^{+0.084}_{-0.087}$ & $+3.805^{+0.086}_{-0.088}$ & \brref{2}{https://pdg.lbl.gov/2026/listings/rpp2026-list-B-zero.pdf\#page=236}{0.0\pm8.0\ }\\[3pt]
$B_s^0\to K^{*+}K^{*-}$ & $-17.76^{+0.39}_{-0.40}$ & $-18.40^{+0.40}_{-0.42}$ & $-19.12^{+0.42}_{-0.44}$ & ---\\[3pt]
$B^0\to D^{*+}D^{*-}$ & $-0.9954^{+0.0127}_{-0.0129}$ & $-0.9887^{+0.0126}_{-0.0129}$ & $-1.0048^{+0.0129}_{-0.0131}$ & \brref{2}{https://pdg.lbl.gov/2026/listings/rpp2026-list-B-zero.pdf\#page=214}{+1\pm9\,}\\[3pt]
$B_s^0\to D_s^{*+}D_s^{*-}$ & $+0.075921^{+0.000012}_{-0.000012}$ & $+0.081754^{+0.000013}_{-0.000013}$ & $+0.073940^{+0.000012}_{-0.000012}$ & ---\\[3pt]
\bottomrule
\end{tabular}
\end{adjustbox}

\vspace{3mm}
\textbf{(b) Other theoretical predictions}\par\vspace{1mm}
\begin{adjustbox}{max width=\textwidth}
\begin{tabular}{@{}lcc@{}}
\toprule
Decay & pQCD & QCDF\\
\midrule
$B^0\to\pi^+\pi^-$ & \brref{18}{https://arxiv.org/pdf/2207.04190v3\#page=38}{-12.8^{+3.3+1.1}_{-3.1-1.1}} & \brref{17}{https://arxiv.org/pdf/hep-ph/0308039v2\#page=53}{+6.5^{+2.1+2.8+0.3+12.8}_{-2.1-3.0-0.1-13.2}}\\[3pt]
$B_s^0\to K^+K^-$ & \brref{33}{https://arxiv.org/pdf/1906.01442v2\#page=14}{+13.2^{+1.6}_{-2.3}} & \brref{17}{https://arxiv.org/pdf/hep-ph/0308039v2\#page=67}{-4.0^{+1.0+2.3+0.5+11.3}_{-1.0-2.0-0.5-10.4}}\\[3pt]
$B^0\to D^+D^-$ & \brref{35}{https://arxiv.org/pdf/0910.1424v2\#page=14}{-0.5^{+0.2+0.4}_{-0.1-0.5}} & ---\\[3pt]
$B_s^0\to D_s^+D_s^-$ & --- & ---\\[3pt]
$B^0\to\rho^+\rho^-$ & \brref{18}{https://arxiv.org/pdf/2207.04190v3\#page=43}{-1.85^{+0.20+0.01}_{-0.11-0.00}} & \brref{36}{https://arxiv.org/pdf/hep-ph/0612290v2\#page=15}{+1^{+0+8}_{-0-4}}\\[3pt]
$B_s^0\to K^{*+}K^{*-}$ & \brref{37}{https://arxiv.org/pdf/1501.00784v2\#page=22}{-8.8^{+8.9+2.9+0.2}_{-2.5-0.5-0.0}} & \brref{34}{https://arxiv.org/pdf/0910.5237v1\#page=30}{-21^{+2+4}_{-1-2}}\\[3pt]
$B^0\to D^{*+}D^{*-}$ & \brref{35}{https://arxiv.org/pdf/0910.1424v2\#page=16}{\sim +0.01} & ---\\[3pt]
$B_s^0\to D_s^{*+}D_s^{*-}$ & --- & ---\\[3pt]
\bottomrule
\end{tabular}
\end{adjustbox}
\par\vspace{2mm}
\begin{minipage}{\textwidth}
\footnotesize

\end{minipage}
\endgroup
\caption{Direct CP asymmetries $C_f$ (in \%) for the selected $B_{(s)}$ decays.
Panel (a) compares our predictions with the available measurements.
Panel (b) gives the pQCD and QCDF predictions.}
\label{tab:cpcomparison}
\end{table}


\FloatBarrier
\section{Conclusion}
In this work we studied eight two-body nonleptonic weak decays of the
 $B^0$ and $B_s^0$ mesons, four into pairs of charged pseudoscalars and
four into pairs of charged vector mesons, covering both charmless and
double-charm final states. Direct CP asymmetries in these decays are sensitive to the weak phase in the CKM matrix. Across the eight channels, the largest decay rate is more than a thousand times the smallest. This wide range lets us test how well the same method describes the hadronic matrix elements for all eight decays. We used generalized naive factorization to calculate the CP-averaged
branching fractions and direct CP asymmetries. The effective coefficients
of Ali, Kramer and L\"u~\cite{AKLcoeff,AKLCP} include the strong phases
that arise from the absorptive parts of penguin loops. The calculation was repeated for
 $N_c^{\mathrm{eff}}=2,3,\infty$, and the predictions were compared
with the current measurements~\cite{PDG,LHCb2025CP} and with selected
pQCD and QCDF results~\cite{BN,Chai2022}.

The branching-fraction results support this choice of framework. In
all seven measured channels the predicted interval overlaps the
experimental one for at least one colour choice, and for
 $\Bbar^0\to\pi^+\pi^-$, $\Bbar_s^0\to K^+K^-$ and
 $\Bbar^0\to\rho^+\rho^-$ it does so for all three choices
(Table~\ref{tab:brcomparison}). With $N_c^{\mathrm{eff}}=2$ for all channels, our predicted branching
fractions overlap the experimental ranges in six of the seven measured
channels. This includes three of the four double-charm decays, even
though naive factorization is expected to work better when the emitted
meson is light and energetic~\cite{BBNS2000}. One
framework with no channel-dependent tuning thus gives rates consistent
with the data from $10^{-6}$ in the charmless channels to $10^{-2}$ in
the double-charm ones. For the only channel still without a
measurement, $\Bbar_s^0\to K^{*+}K^{*-}$, we predict
 $(5.26^{+2.25}_{-1.81})\times10^{-6}$ at $N_c^{\mathrm{eff}}=3$, an
interval that overlaps the pQCD and QCDF ranges and can be tested by
future data.

The direct CP asymmetries show what a minimal and transparent treatment
of the strong phases can do. With real coefficients, naive
factorization gives $C_f=0$; here the absorptive penguin parts of the
effective coefficients generate a relative strong phase and a nonzero
asymmetry in all eight channels. The predictions are stable: each sign
is unchanged across the full colour scan, and the shift stays below
 $0.5$ percentage points in seven of the eight channels. Of the six
channels with measured asymmetries, our predictions fall within the
experimental ranges in four, $\Bbar^0\to D^+D^-$,
 $\Bbar_s^0\to D_s^+D_s^-$, $\Bbar^0\to\rho^+\rho^-$ and
 $\Bbar^0\to D^{*+}D^{*-}$, although the experimental uncertainties
there ($8$ to $18$ percentage points) still allow a vanishing
asymmetry. For the two channels still without a measurement we give
predictions: $C_f=(-18.40^{+0.40}_{-0.42})\%$ for
 $B_s^0\to K^{*+}K^{*-}$, the largest asymmetry in our sample and close
to the QCDF value, which a future measurement can test, and for $B_s^0\to D_s^{*+}D_s^{*-}$, we predict a small positive asymmetry,
$C_f\simeq+0.08\%$.

For both $\pi^+\pi^-$ and $K^+K^-$, our branching fractions agree with
experiment within uncertainties for all three colour choices, yet our
direct CP asymmetries have the opposite signs to those measurement.
At $N_c^{\mathrm{eff}}=3$, we predict $+9.07\%$ for $\pi^+\pi^-$,
compared with the measured $(-31.4\pm3.0)\%$. For $K^+K^-$, we predict
$-6.39\%$, compared with the measured $(+16.2\pm3.5)\%$. The agreement with the measured branching fractions suggests that our
calculation captures the overall size of the decay amplitudes in these
two channels. The sign discrepancies in the direct CP asymmetries
suggest, however, that the perturbative QCD corrections included in
the effective coefficients may not fully account for the relative
strong phase between the tree and penguin amplitudes. Our signs
agree with the QCDF results in this respect, whereas pQCD obtains the
measured signs~\cite{Chai2022,Yan2019}, so the pattern is
method-dependent within the Standard Model. In these two channels, the direct CP asymmetries are more sensitive
to our treatment of the strong phases than the branching fractions are.
We therefore need to understand these phases better before drawing
any conclusions about new physics from the sign differences.

This work is useful in several directions. For experiment, it provides
the branching fraction and a sizeable direct asymmetry for
 $\Bbar_s^0\to K^{*+}K^{*-}$, which future measurements can test, together
with a small asymmetry for $\Bbar_s^0\to D_s^{*+}D_s^{*-}$. For
phenomenology, comparisons of CP violation in different $B$ decays help test whether
the same CKM parameters can account for the data~\cite{London2020,Fleischer2024}.
In this work, we use those parameters as inputs and examine how well
one treatment of the hadronic amplitudes describes branching fractions
and direct CP asymmetries in both $b\to d$ and $b\to s$ transitions,
including charmless and double-charm final states. Finally, the derivations
documented here, the Fierz rearrangements, the CP-conjugate amplitude
construction and the polarization-summed vector rates, are reusable
building blocks for extending the calculation to further nonleptonic
channels.

Several extensions follow naturally. In the present calculation, we kept the
effective coefficients fixed when estimating uncertainties. A first step
would be to recalculate these coefficients for different renormalization
scales and gluon virtualities in the penguin loops, then check whether the prediction changes. Long-distance rescattering, which can also
generate strong phases, would need to be studied separately. Other extensions include decays
into a vector and a pseudoscalar meson and, for final states common
to both neutral mesons, the mixing-induced CP asymmetries $S_f$. The most direct experimental test would be to measure both the
CP-averaged branching fraction and the direct CP asymmetry in
$B_s^0\to K^{*+}K^{*-}$. For
$B_s^0\to D_s^{*+}D_s^{*-}$, the branching fraction is already
measured. A measurement of its direct CP asymmetry would test our
prediction of a value close to zero.

\section*{Declaration of AI-assisted language editing}

The authors have used AI tools, only for language editing and improving the readability of the manuscript. The authors have reviewed and edited the manuscript and take full responsibility for its scientific content.

\FloatBarrier

\end{document}